\documentclass[%
 reprint,
superscriptaddress,
 amsmath,amssymb,
 aps,pre,hyphens,floatfix
]{revtex4-2}

\usepackage[]{amsmath}
\usepackage{bm}
\usepackage{mathrsfs}
\usepackage{mathtools}
\usepackage{enumerate}
\usepackage[usenames,dvipsnames,svgnames,table]{xcolor}
\usepackage{IEEEtrantools}
\usepackage{graphicx}
\usepackage{array}
\usepackage{multirow}
\usepackage{verbatim}
\usepackage{pifont}
\usepackage{soul}
\usepackage{etoolbox}\robustify{\st}
\usepackage{tabularx}
\usepackage{booktabs,siunitx}
\usepackage[T1]{fontenc}
\usepackage[dvipdfmx,colorlinks=true,linkcolor=blue,citecolor=blue,urlcolor=blue]{hyperref}

\DeclareRobustCommand{\cmark}{\ding{51}}%

\newcommand{\ud}{\mathrm{d}}

\newcommand{\mycomment}[1]{}

\begin{document}

\preprint{APS/123-QED}

\title{Critical behavior of the susceptible-infected-recovered model
with quenched superspreaders and strong disorder}

\author{Shengfeng Deng}
\affiliation{School of Physics and Information Technology, Shaanxi
Normal University, Xi'an 710061, China}

\author{Yu Zhang}
\email{yzhang@physik.uni-bielefeld.de}
\affiliation{ Fakult\"{a}t f\"{u}r Physik, Universit\"{a}t Bielefeld,
D-33615 Bielefeld, Germany}

\author{Li Chen}
\email[]{chenl@snnu.edu.cn}
\affiliation{School of Physics and Information Technology, Shaanxi
Normal University, Xi'an 710061, China}

\author{G\'eza \'Odor}
\email[]{odor@mfa.kfki.hu}
\affiliation{Institute of Technical Physics and Materials Science,
HUN-REN Center for Energy Research, P.O. Box 49, H-1525 Budapest,
Hungary}

\date{\today}

\begin{abstract}
The susceptible-infected-recovered (SIR) model on regular lattices
exhibits a continuous nonequilibrium phase transition belonging to the
dynamical isotropic percolation (DIP) universality class. While the
Harris criterion predicts that this fixed point should be stable
against weak quenched disorder, the impact of extreme heterogeneities
remains largely unexplored. By performing extensive Monte Carlo
simulations to investigate the critical behavior of the
two-dimensional SIR model subject to quenched bimodal
disorder---mimicking localized superspreader hot spots---and strong
power-law distributed disorder, this work demonstrates that the
critical scaling properties of the SIR model are remarkably robust
against both types of extreme disorder. For superspreader disorder,
the critical properties are unaltered even when the interaction
neighborhood is substantially expanded to enhance the impact of
infected individuals. For power-law distributed disorder, the DIP
universality persists at disorder strengths many orders of magnitude
beyond any conventional weak disorder. In the strong-disorder limit,
we attribute this robustness to the mapping of the eventual outbreak
onto site percolation of effectively infectious individuals, which
accounts for the critical points. However, when the recovery rate must
be tuned to vanishingly small values to maintain criticality, the
transmission delays become extremely broadly distributed, inducing a
drastically prolonged crossover. Before a crossover time that grows
exponentially with the disorder parameter, infected individuals hardly
recover and the epidemic spreads as a susceptible-infected-like
process, with nonuniversal effective plateau exponents that resemble
anomalous scaling; only afterwards does the dynamics relax toward the
DIP fixed point. Our results therefore rule out both an
infinite-randomness fixed point and a Griffiths phase for the
disordered SIR model, in stark contrast to the directed percolation
class.
\end{abstract}

\maketitle


\section{Introduction \label{sec:1}}
Stochastic reaction systems with an active-to-absorbing phase
transition are fundamental for understanding a wide variety of natural
and sociological phenomena \cite{hinrichsen2000,odor2008,henkel2008}.
Among these, the susceptible-infected-recovered (SIR) model, initially
proposed to describe the spread of
epidemic diseases \cite{kermack1927,*bailey1975,*murray2002}, is one
of the most well-known models besides the directed percolation (DP)
model \cite{hinrichsen2000,janssen2005field}. This model and its
variants have been extensively applied to realistic transmission
modeling for diseases such as rubella \cite{amaku2003}, cholera
\cite{hartley2006}, hepatitis \cite{zou2010}, influenza
\cite{kim2020}, and COVID-19
\cite{calafiore2020,*walker2020,*mukhamadiarov2021,*odor2021e},
just to name a few. In a broader context, the SIR model is also
applicable to the spread of certain non-conserved agents, be it a
burning fire in a forest \cite{stauffer2018}, an active reactant in
autocatalytic chemical reactions \cite{simon2020}, or a rumor in
society \cite{zhao2013}.

In the standard SIR model, individuals are categorized into
susceptible ($S$), infected ($I$), and recovered ($R$) states, with
the unidirectional process $S \rightarrow I \rightarrow R$ occurring
exclusively through local contacts and
the recovery of infected individuals. Driven
by the competition between infection and recovery rates, the process
undergoes a continuous nonequilibrium phase transition, which defines
the boundary between two distinct phases: the \emph{active}
infection-dominant phase, where the epidemic spreads indefinitely
across a large population, and the \emph{absorbing} recovery-dominant
phase, where the pathogen eventually dies out and the system settles
into an inactive, infection-free state. On regular $d$-dimensional
lattices, extensive numerical simulations
\cite{grassberger1983,grassberger1997,munoz1999,dammer2004,souza2010,tome2010,souza2011}
and field-theoretic analyses
\cite{janssen1985,cardy1985,janssen2005field} have profoundly
established that this transition pertains to the dynamical
isotropic percolation (DIP) universality class, even if the
individuals are partially immunized
\cite{grassberger1997,jimenez2003,dammer2004}.

The aforementioned studies are usually limited to homogeneous
couplings. However, just like impurities and defects are commonly
present in materials and may be essential in determining their
critical properties \cite{mccoy1968,yoon1997}, the introduction of
quenched spatial disorder can fundamentally alter the critical
landscape of nonequilibrium
models~\cite{hooyberghs2003,hooyberghs2004}. According to the Harris
criterion \cite{harris1974}, weak quenched disorder should be
irrelevant as a system is coarse-grained, provided the dimensionality
$d$ and the spatial correlation length exponent $\nu_{\perp}$ of the
pure system satisfy the inequality
\begin{equation}
	d \nu_{\perp} > 2\,.
	\label{eqs:harris}
\end{equation}
The DP universality class violates this criterion in all dimensions
$d<d_c=4$ (see the corresponding $\nu_{\perp}$ values in
Refs.~\cite{hinrichsen2000,henkel2008}), leading to scarce
experimental observations of its clean critical properties except for
the convincing verifications in ferrofluidic spikes \cite{rupp2003}
and turbulent liquid crystals \cite{takeuchi2009}. Vojta and Dickison
found that, even with fairly weak disorder, the DP class is controlled
by an infinite-randomness fixed point (IRFP) with activated scaling at
criticality, and the region between the clean and the dirty critical
points features a Griffiths phase with continuously varying exponents
\cite{vojta2005}. Moreover, the clean DP fixed point is unstable
against various types of disorder that are associated with extensions
of the Harris criterion \cite{vojta2016}, such as temporal disorder
\cite{jensen1996,barghathi2016}, correlated disorder
\cite{ibrahim2014}, diffusion disorder \cite{anfray2026}, and even
topological disorder on networks \cite{juhasz2012}.

In stark contrast to the DP class, the DIP class, being cast to
isotropic percolation in the static limit, fulfills the Harris
criterion in all dimensions; see the $\nu_{\perp}$ exponents inferred from
percolation in Table~\ref{tab:nu}. Hence, the SIR model, pertaining to
the DIP class, is expected to display the clean DIP critical behavior
against weak quenched spatial disorder.

\begin{table}[!t]
\scriptsize
\centering
	\setlength{\tabcolsep}{0.125em}
	\caption{The correlation length exponent $\nu_{\perp}$ for the DIP class in dimensions larger than the lower critical dimension $d_c^l=1$.}
\begin{tabular*}{\linewidth}{@{\extracolsep{\fill}}cccccc}
		\toprule
	$\,\,\,d$ & $d=2$ & $d=3$ &
	$d=4$ & $d=5$ & $d \ge d_c=6$  \\
                \midrule
		$\nu_{\perp}$ & 4/3\cite{bunde1991} & 0.8762(7)\cite{brzeski2022} &
		0.6845(6)\cite{tan2020} & 0.5757(7)\cite{tan2020} & 1/2\cite{bunde1991} \\
		$d \nu_{\perp} > 2$ & \protect\cmark & \protect\cmark & \protect\cmark & \protect\cmark & \protect\cmark \\
		\bottomrule
\end{tabular*}
 \label{tab:nu}
\end{table}

For static percolation, various types of disorder have been studied.
Site-diluted percolation can be realized by diluted ferromagnets at
zero temperature~\cite{stauffer1975}, which was experimentally
confirmed to display critical properties of the percolation class at
the percolation threshold \cite{kaul1994}. When an external background
field is superposed with a quenched random field, the percolation
transition was shown to remain in the standard 3D percolation class,
until long-range correlations emerge and alter the critical
properties at vanishing background field~\cite{seppala2002}.
Furthermore, neither random deposition of polyatomic species on 
site-diluted lattices~\cite{cornette2006} nor occupying bonds by
considering random transmission radii~\cite{kundu2016} changes the
nature of the percolation transition. However, conductivity properties
of percolating media may depend on the disordered pore
sizes~\cite{berg2023} or the disordered resistances~\cite{wu2005}. It
should also be noted that the extended Harris criterion is obeyed by
percolation systems with long-range-correlated quenched
disorder~\cite{weinrib1983,weinrib1984,schrenk2013}. In particular,
perfectly correlated disorder in one direction drives standard 2D
percolation away to new random fixed points~\cite{juhasz2002}.

It is also straightforward to introduce quenched disorder into the SIR
model through the reaction rates or the underlying
topology~\cite{newman2002b,sander2003}. Forg{\'a}cs \emph{et al.}
found that spatial obstacle disorder for SIR-type agents lowers
infection for low transmissibility, but its impact on the critical
properties was not discussed~\cite{forgacs2022}. Mukhamadiarov and
T\"{a}uber studied the SIR model on site-diluted lattices and
suggested that the process manifests the same critical behavior as the
DIP class in the asymptotic large-scale and long-time regime, but the
crossover behavior for smaller system sizes could lead to misleading
conclusions~\cite{ruslan2022}. Ferraz introduced additional,
disordered links to the next-nearest neighbors on square lattices,
which merely led to the DIP critical exponents~\cite{ferraz2022}. The
same author later claimed that bond-diluted disorder leads to
dilution-rate-dependent critical behavior for the SIR
model~\cite{ferraz2024}, which, due to the utilized small system
sizes, can not be ruled out as a consequence of the crossover
behavior demonstrated in Ref.~\cite{ruslan2022}.

In view of these mixed findings for disordered SIR dynamics, we investigate 
the model under extreme forms of disorder to elucidate the effects of disorder
on the DIP universality class. Such extreme forms of disorder are of
significance both for understanding real-world spreading phenomena and for 
probing the limits of nonequilibrium universality in statistical physics.
Real-world epidemic outbreaks are frequently characterized by extreme spatial
heterogeneities, such as the presence of localized ``superspreaders''
or heavily skewed infectiousness distributions~\cite{sakaguchi2021,odor2021}. While the
Harris criterion guarantees stability against weak perturbations, it
is imperative to investigate to what extent this robustness extends to
the regime of strong, non-perturbative disorder. To this end, we study
the SIR model on a two-dimensional lattice subjected to two forms of
extreme heterogeneity: quenched bimodal superspreaders and strong
power-law disorder in the transmission rates. We focus on how these
extreme spatial inhomogeneities affect the transient and asymptotic
critical scaling behavior of the system, and whether they can drive
the system away from the DIP fixed point, e.g., toward an IRFP as in
the DP class~\cite{hooyberghs2003,vojta2005}. We further examine whether disorder will
induce crossover effects on the asymptotic critical scaling, similar
to what occurs in quantum criticality~\cite{carlon2001}. By resorting 
to large-scale seed simulations, we find that, in the asymptotic limit,
the DIP critical properties of the SIR model are quite robust against 
both types of disorder.

The remainder of this paper is organized as follows: In
Sec.~\ref{sec:2}, we introduce the disorder models and the seed
simulation method. In Sec.~\ref{sec:3}, we demonstrate the robustness
of the DIP critical behavior against superspreader disorder.
Section~\ref{sec:4} is devoted to strong power-law disorder, where we
map the eventual outbreak onto site percolation in the strong-disorder
limit and analyze the ensuing crossover from an SI-like transient to
the DIP scaling. Finally, Sec.~\ref{sec:5} summarizes this work and
provides a brief outlook.

\section{Model and simulation method \label{sec:2}}
The standard SIR spreading dynamics are driven by the following two
competing stochastic processes:
\begin{IEEEeqnarray}{rCl}
	\text{Infection:} & \quad &  S + I \xrightarrow{\lambda} I + I\,, \\
	\text{Recovery:} & \quad & I\xrightarrow{\nu}R\,.
\end{IEEEeqnarray}
To adequately capture the spatial scale of infections and investigate
the resilience of the DIP class, we define the model on a
two-dimensional square lattice with each site being exclusively
occupied by exactly one $S$, $I$, or $R$ individual.

\subsection{Quenched Spatial Disorder Distributions}
\label{subsec:disorder}
Quenched spatial disorder is introduced by assigning individual,
time-independent reaction rates to each lattice site $i$:
\begin{IEEEeqnarray}{rCl}
	\text{Infection:} & \quad &  S + I \xrightarrow{\lambda_i} I + I\,, \\
	\text{Recovery:} & \quad & I\xrightarrow{\nu_i}R\,,
\end{IEEEeqnarray}
where both rates $\lambda_i$ and $\nu_i$ take effect when site $i$ is
occupied by an active $I$ individual. In what follows, we examine two
highly skewed disorder distributions.

\subsubsection{Bimodal Disorder with Superspreaders}
\label{subsubsec:bimodal}

\begin{figure}[!tbp]
	\centering
	\begin{tabular}{cc}
	\includegraphics[width=0.22\textwidth]{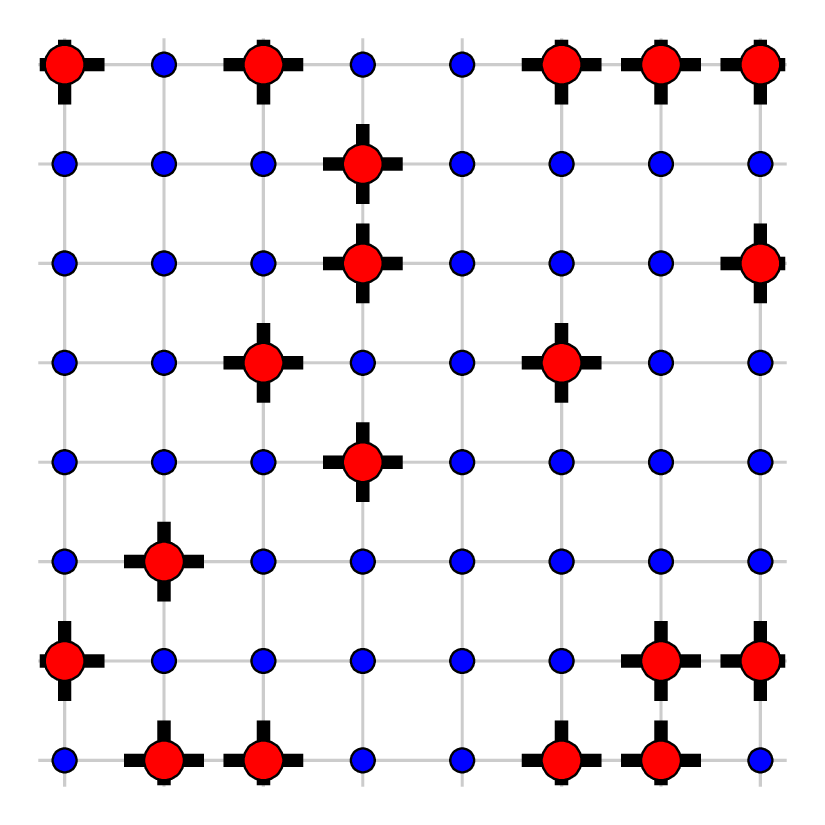} &
	\includegraphics[width=0.22\textwidth]{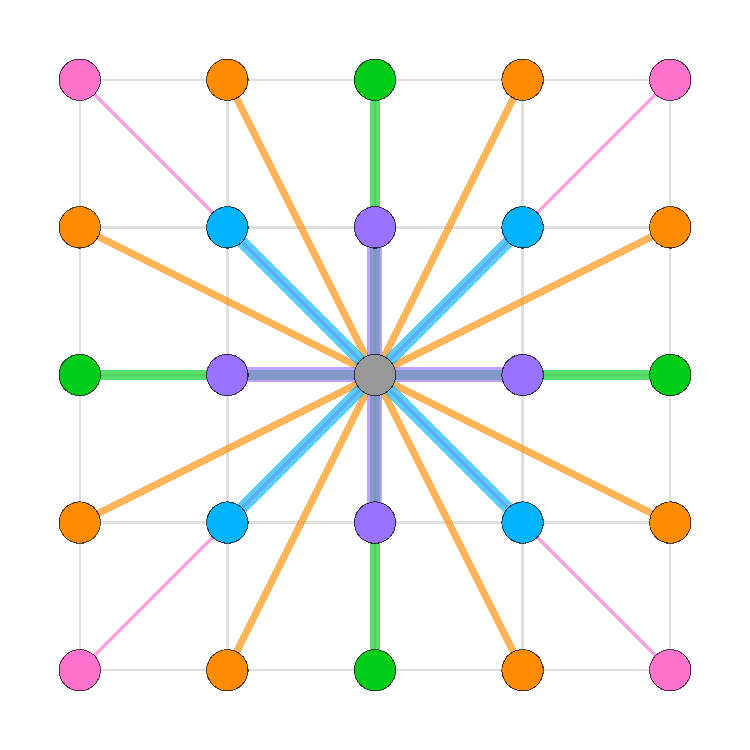} 
        \end{tabular}
	\caption{(Left) Schematic of the bimodal disordered SIR model
	on a square lattice. Superspreaders are marked in red, with
their enhanced infection rate ($\lambda_i=1$) represented by bold
emanating edges. (Right) Five levels of neighbors of the central gray
site on an expanded lattice, determined by Euclidean distance, where
$l_n=1\ \text{(purple)}, 2\ \text{(blue)}, 3\ \text{(green)}, 4\
\text{(orange)}, 5\ \text{(pink)}$.}
	\label{fig:lattl}
\end{figure}

In Ref.~\cite{sakaguchi2021}, it was shown that in the presence of
superspreader hot spots, which are more infectious than the normal
spreaders, the epidemic manifests a slow power-law decay instead of an
exponential decay. A natural question would be whether such a slower
decay gives rise to long-surviving infectious rare regions, leading to
a Griffiths phase near the critical point \cite{vojta2006}. To
investigate this possibility regarding realistic epidemiological
scenarios featuring highly infectious superspreaders, we sample the
local transmission rates $\lambda_i$ from the following asymmetric
bimodal probability distribution:
\begin{equation}
	P(\lambda_i) = (1 - q) \delta(\lambda_i - \lambda) + q \delta(\lambda_i - 1)\,,
	\label{eq:bimodal}
\end{equation}
where $\delta(x)$ is the Dirac delta function, $q \in [0,1]$
represents the fixed concentration of superspreaders within the
population, and $\lambda$ denotes the transmission rate of normal
spreaders. Superspreaders possess the maximum possible infectivity,
$\lambda_{i} = 1$; see the illustration in the left panel of
Fig.~\ref{fig:lattl}. Note that the above distribution is normalized
by assuming the right-continuous convention for the Heaviside step
function, $H(0)=1$, at the upper integration limit $\lambda_i=1$.

It is customary to set $\nu=1-\lambda$ for the clean system. However,
since the critical point $\lambda_c(q)$ decreases monotonically with
$q$, the corresponding recovery rate at criticality increases with
$q$, thereby suppressing the lifespans of infectious individuals. To
examine the effect of prolonged infectious periods among either the
superspreaders or all spreaders, we consider two distinct assignments
for the recovery rates:
\begin{IEEEeqnarray}{rCl}
	\text{\textbf{Model I:}} & \quad & \nu_i = \nu_s = \mathrm{const} \quad \text{(for superspreaders)}\,, \nonumber \\
	                & \quad & \nu_i = 1-\lambda  \quad \text{(for normal spreaders)}\,,\nonumber \\
	\text{\textbf{Model II:}} & \quad & \nu_i = \nu = \mathrm{const} \quad \text{(for all spreaders)}\,. \nonumber
\end{IEEEeqnarray}
By fixing $\nu_s$ (or $\nu$ in Model II) to a smaller value, the
superspreaders remain active for significantly longer periods,
creating persistent hot spots of high infectivity that may challenge
the stability of the clean critical point.

Previously, we studied the scenario where $\lambda_i$ follows the
distribution \eqref{eq:bimodal} and $\nu_i=1-\lambda$, finding that
the critical properties remain unchanged even when $q$ is increased to
$0.5$ \cite{odor2021}. Hence, to further amplify the impact of
superspreaders, rather than restricting interactions strictly to
nearest neighbors, we expand the interaction neighborhood around any
given site $i$ based on the Euclidean distance $d_{ij} = \sqrt{(x_i -
x_j)^2 + (y_i - y_j)^2}$ between sites $i$ and $j$. As illustrated in
the right panel of Fig.~\ref{fig:lattl}, the interaction range is
dictated by the neighbor level $l_n$, with $d_{ij(n)}$ and the
cumulative number of interacting neighbors $N_n$ expanding as
$d_{ij(n)}=\sqrt{1}, \sqrt{2}, \sqrt{4}, \sqrt{5}, \sqrt{8}, \dots$
and $N_n = 4, 8, 12, 20, 24, \dots$ for successive neighbor levels
$l_n = 1, 2, 3, 4, 5, \dots$, respectively.

\subsubsection{Strong Piecewise Power-Law Disorder}
\label{subsubsec:powerlaw}

\begin{figure}[!tbp]
	\centering
	\includegraphics[width=0.48\textwidth]{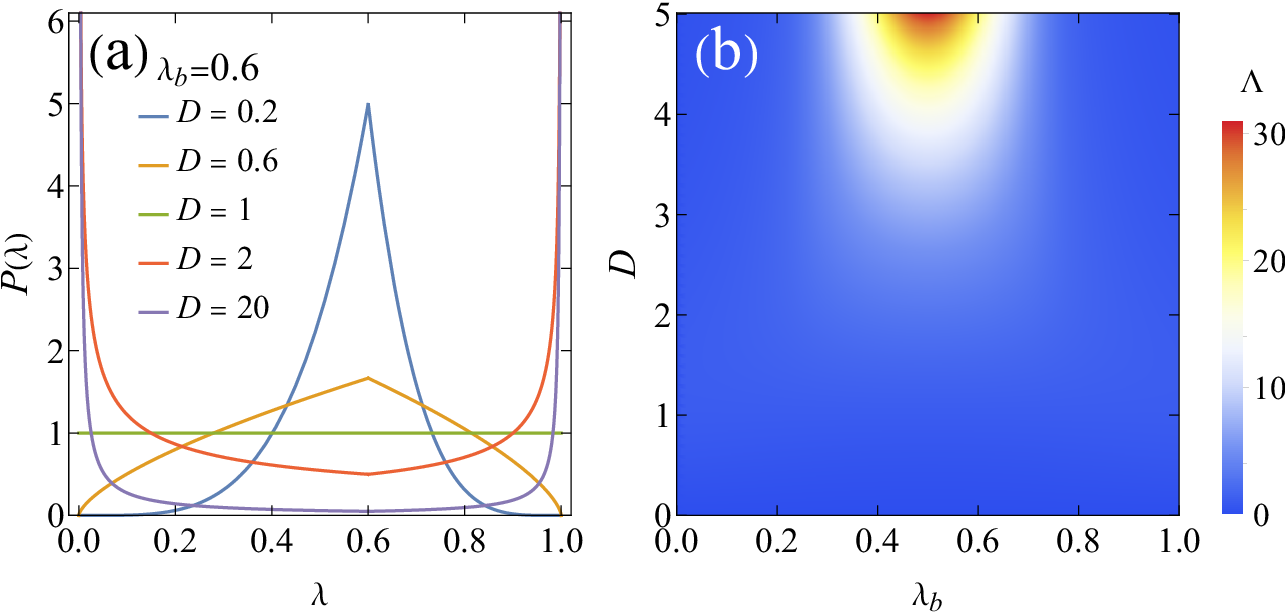}
	\caption{(a) PDF of the transmission rate from
	Eq.~\eqref{eq:powdisorder} for $\lambda_b=0.6$ and various
	disorder parameters $D$. (b) Disorder strength $\Lambda$ from
	Eq.~\eqref{eq:sdisorder} as a function of $\lambda_b$ and
	$D$.}
	\label{fig:powdisorder}
\end{figure}

To explore the regime of extremely strong disorder, we define a
piecewise power-law distribution for the transmission rates
$\lambda_i$ \cite{juhasz2002,igloi2005}:
\begin{equation}
    P(\lambda_i) = \begin{cases}
	    \frac{1}{D} \left(\frac{\lambda_i}{\lambda_b} \right)^{-1 + 1/D} & \text{for } 0 < \lambda_i \le \lambda_b, \\
      & \\
       \frac{1}{D} \left(\frac{1-\lambda_i}{1-\lambda_b} \right)^{-1 + 1/D} & \text{for } \lambda_b < \lambda_i < 1,
   \end{cases}
   \label{eq:powdisorder}
\end{equation}
where the breakpoint $\lambda_b \in (0,1)$ divides the domain into two
power-law regimes situated close to 0 and 1, respectively. Moreover,
this distribution situates $\lambda_i$ within the lower and the upper
branches with probabilities $\lambda_b$ and $1-\lambda_b$,
respectively. Larger values of $D$ introduce wider, non-Gaussian
fluctuations, squeezing $\lambda_i$'s toward either total inertness
($\lambda_i \to 0$) or maximum infectivity ($\lambda_i \to 1$);
cf.~Fig.~\ref{fig:powdisorder}(a). Following Ref.~\cite{juhasz2002},
the strength of disorder can be defined as the broadness of the
distribution:
\begin{equation}
	\Lambda = \frac{\lambda_{3/4}-\lambda_{1/4}}{1-\lambda_{3/4}+\lambda_{1/4}}\,,
	\label{eq:sdisorder}
\end{equation}
where $\lambda_{1/4}$ and $\lambda_{3/4}$ are the positions at which
the cumulative integral
$\Pi(\lambda)=\int_{0}^{\lambda}P(\lambda')\mathrm{d}\lambda'$ takes
the values $1/4$ [$\Pi(\lambda_{1/4})=1/4$] and $3/4$
[$\Pi(\lambda_{3/4})=3/4$], respectively. As shown in
Fig.~\ref{fig:powdisorder}(b), in the region $1/4<\lambda_b<3/4$,
$\Lambda$ increases exponentially with $D$ for a fixed $\lambda_b$,
and at $\lambda_b=1/2$, $\Lambda=2^{D}-1$.

Numerically, values of $\lambda_i$ are explicitly generated via
inverse transform sampling from a uniform random variable $u \in
[0,1]$~\cite{nc2007}:
\begin{equation}
    \lambda_i = \begin{cases}
        \displaystyle \lambda_b \left( \frac{u}{\lambda_b} \right)^D & \text{for } u \le \lambda_b, \\
        & \\
        \displaystyle 1 - (1 - \lambda_b) \left( \frac{1 - u}{1 - \lambda_b} \right)^D & \text{for } u > \lambda_b.
    \end{cases}
\end{equation}

The recovery rate $\nu_i = \nu$ in this scenario is kept perfectly
uniform across all sites. There are two protocols to reach at
criticality though, giving rise to two additional models:
\begin{IEEEeqnarray}{rCl}
	\text{\textbf{Model III:}} & \quad & \text{fixing $\nu$ and $D$, varying $\lambda_b$}\,, \nonumber \\
	\text{\textbf{Model IV:}} & \quad & \text{fixing $\lambda_b=\frac{1}{2}$ and $D$, varying $\nu$}\,. \nonumber
\end{IEEEeqnarray}
For Model III, one does not have \textit{a priori} knowledge of the
critical point $\lambda_{bc}$ and the ensuing $\Lambda_c$; Model IV,
on the other hand, permits direct control of the $\nu$-independent
disorder strength $\Lambda$ by specifying the value of $D$.

\subsection{Seed simulation and scaling observables}
\label{subsec:algorithm}

For clean systems, to fully account for spatiotemporal fluctuations and correlations of the reaction processes that increasingly become crucial for low-dimensional systems near criticality \cite{hinrichsen2000}, one can resort either to a
field-theoretic analysis \cite{janssen1985,janssen2005field,tauber2014}, or to a straightforward Monte Carlo simulation of the stochastic reactions \cite{grassberger1983,tome2010}. Despite the partial success of functional \cite{dupuis2021,wiese2022} and strong disorder \cite{igloi2005} renormalization group approaches, disordered systems remain notoriously difficult to tackle theoretically, due to ergodicity breaking, rugged free-energy landscapes, and the frequent failure to self-average~\cite{parisi1986,parisi2010}. In this work, we resort to straightforward seed simulations to study the critical properties of the disordered SIR process on a two-dimensional lattice that mimic growth in an infinite medium~\cite{henkel2008}. 

The system is updated by focusing exclusively on the expanding fronts of the epidemic as follows:

(i) For a two-dimensional lattice $\mathbf{x}$ of size $N=L \times L$, two dynamical lists $\mathbf{L}_I$ and $\mathbf{L}_R$, keeping track of the active sites and the recovered sites at time $t$, respectively, are maintained to trace the updates. Each site $x_i$ can assume one of the $S$, $I$, or $R$ states. Disorder parameters---the infection probability $\lambda_i$ and recovery probability $\nu_i$---are assigned to each site $i$ prior to simulation based on the disorder model as introduced in Sec.~\ref{subsec:disorder}. Initially, only the site located at the center of the lattice is activated as the infection seed, while the rest of the system consists of purely susceptible individuals. Accordingly, $\mathbf{L}_I$ contains the center site and $\mathbf{L}_R$ is empty at $t=0$.

(ii) At each Monte Carlo time step $t$, the elements of $\mathbf{L}_I$ are randomly shuffled into a sequence $\mathbf{L}'_I$ to implement random sequential updates. For each active infected site $i$ in $\mathbf{L}_I'$, the algorithm iterates through its $N_n$ pre-calculated neighbors $j$, determined by the neighbor level $l_n$. If neighbor $j$ is susceptible ($S$), an infection attempt occurs with probability $\lambda_i$, with $j$ appended to a temporary infection buffer $\mathbf{B}_I$. Simultaneously, with probability $\nu_i$, site $i$ attempts recovery, with successful attempts appended to a temporary recovery buffer $\mathbf{B}_R$.

(iii) After evaluating all active elements in $\mathbf{L}'_I$, the temporary buffers are resolved. Newly infected sites collected in $\mathbf{B}_I$ are added to the dynamical active list $\mathbf{L}_I$, and their states are updated from $S$ to $I$. Recovered sites in $\mathbf{B}_R$ are permanently removed from $\mathbf{L}_I$, added to $\mathbf{L}_R$, and their state is set to $R$. Following these updates, the MC time step $t$ is incremented by one.

(iv) Steps (ii) and (iii) are repeated until the maximum prescribed simulation time is reached, or the lattice border is hit, or the infection dies out.

To characterize the spatiotemporal growth of epidemic clusters near
criticality,  we track the following key scaling observables: The \emph{average number of infected individuals}, $N_I(t)$, averaged over all runs; the \emph{survival probability}, $P_{\mathrm{sur}}(\lambda,t)$, defined as the fraction of total runs that remain active at time $t$ [i.e., maintaining $N_I(t) > 0$]; and the \emph{mean-square radius of infected sites}, $R_I^2(\lambda,t)$, averaged over surviving realizations.

Denoting the control parameter by $\tau$ and the distance to the critical threshold $\tau_c$ by $\Delta = \tau - \tau_c$, the dynamics near criticality obey the standard scaling hypotheses \cite{henkel2008,janssen2005field}:
\begin{IEEEeqnarray}{rCl}	
	N_I(\Delta,t,L) &=& t^{\theta_I} \, \hat{N}_I\left( \Delta^{\nu_{\parallel}} t, t/L^z \right), \IEEEyesnumber* \phantomsection\label{eqs:observs} \IEEEyessubnumber* \label{eqs:NI} \\
	P_{\mathrm{sur}}(\Delta,t,L) &=& t^{-\delta} \, \hat{P}_{\mathrm{sur}}\left( \Delta^{\nu_{\parallel}} t, t/L^z\right), \\
	R_I^2(\Delta,t,L) &=& t^{Z_I} \, \hat{R}_I^2\left( \Delta^{\nu_{\parallel}} t, t/L^z \right),
\end{IEEEeqnarray}
where $\hat{N}_I$, $\hat{P}_{\mathrm{sur}}$, and $\hat{R}_I^2$ denote universal scaling functions. At the critical point ($\Delta = 0$), these scaling relations reduce to pure power laws:
\begin{equation}
	\label{eqs:exps}
	N_I(t) \sim t^{\theta_I}, \quad P_{\mathrm{sur}}(t) \sim t^{-\delta}, \quad R_I^2(t) \sim t^{Z_I},
\end{equation}
where $\theta_I$, $\delta$, and $Z_I = 2/z = 2\nu_\perp/\nu_{\parallel}$ are the critical exponents and $z$ is the dynamical exponent. The spatial correlation length $\xi$ and characteristic timescale $t_c$ diverge near the transition point according to $\xi \sim \Delta^{-\nu_\perp}$ and $t_c \sim \xi^{z} \sim \Delta^{-\nu_{\parallel}}$, respectively. By analogy, the counterparts for recovered individuals ($R$) are governed by corresponding critical power laws \cite{deng2020}:
\begin{equation}
	\label{eqs:Rexps}
    N_R(t) \sim t^{\theta_R}, \quad R_R^2(t) \sim t^{Z_R}.
\end{equation}
For the clean two-dimensional SIR model, these exponents take the DIP values ($\theta_I \approx 0.586$, $\delta \approx 0.092$, $Z_I = Z_R = Z \approx 1.771$, and $\theta_R \approx 1.586$) \cite{munoz1999,deng2023}; also cf.~Table~\ref{tab:exps}. 

These exponents are not independent, but are related through the following relations \cite{munoz1997,deng2023}:
\begin{IEEEeqnarray}{rCl}
	\theta_I &=& \frac{d Z}{2}-2\delta-1\,; \label{eqs:hyper}\\
	\theta_R &=& \theta_I+1\,. \label{eqs:thetaIR}
\end{IEEEeqnarray}
Equation~\eqref{eqs:thetaIR} can be roughly understood with a mean-field argument via $N_R(t)\sim \int N_I(t)\,\ud t$. More rigorously, one first notes that, owing to its fractal structure, the size of the recovered cluster scales as $\xi^{d_f}\sim t^{d_fZ/2}$ in a surviving run, where $d_f$ denotes the fractal dimension \cite{stauffer2018}. The average size of recovered clusters for all runs then scales as the product of this expression and the survival probability, $N_R(t)\sim t^{d_f Z/2-\delta}$. By utilizing the scaling relations $\delta=\beta/\nu_{\parallel}=\beta Z/2\nu_{\perp}$ and $d_f=d-\beta/\nu_{\perp}$ \cite{stauffer2018,janssen2005field}, where $\beta$ is the exponent associated with the percolation probability, we arrive at $N_R(t) \sim t^{dZ/2-2\delta}=t^{\theta_I+1}$.

Note that in the presence of quenched disorder, the mean value of any observable $\mathcal{O}$ is calculated as $[\langle \mathcal{O} \rangle]_{\mathrm{av}}$, as tacitly assumed in Eqs.~\eqref{eqs:observs}--\eqref{eqs:Rexps}, where the thermal ensemble average $\langle \dots \rangle$ is performed first for a frozen disorder realization, and $[\dots]_{\mathrm{av}}$ denotes disorder averaging. In practice, by utilizing the linearity of the observables in Eqs.~\eqref{eqs:observs}--\eqref{eqs:Rexps}~\footnote{To determine if an observable is linear, the test is whether the quantity can be fully calculated from a single stochastic run before any ensemble averaging takes place. Even though the mean-square radius has a ``square'' in its name, it is a linear observable, because the geometric quantity $R^2(t)$ can be determined in each run. In each run, $P_{\mathrm{sur}}(t)$ takes the value 1 if the infection is still active at time $t$, and 0 if it has died out.}, we perform exactly one thermal trajectory for each disorder realization, as justified in Appendix~\ref{appA}.

For strongly disordered systems, the critical properties may be controlled by an IRFP. The distribution of observables then becomes extremely broad and the scaling $t_c\sim\xi^{z}$ is replaced by the activated dynamical scaling
\begin{equation}
	\ln(t_c)\sim \xi^{\psi}\,,
	\label{eqs:activated}
\end{equation}
leading to logarithmic time dependencies at criticality \cite{hooyberghs2003,vojta2005}
\begin{equation}
	\label{eqs:logexps}
	N_I(t) \sim [\ln(t)]^{\bar{\theta}_I}, \ P_{\mathrm{sur}}(t) \sim [\ln(t)]^{-\bar{\delta}}, \ R_I^2(t) \sim [\ln(t)]^{\bar{Z}_I}\,.
\end{equation}
In Eq.~\eqref{eqs:activated}, $z$ is formally infinite, suggesting that the dynamics is extremely slow. We will examine this possibility in Sec.~\ref{sec:4}.

\section{Robustness Against Superspreader Disorder \label{sec:3}}
In this section, we show that the critical properties of the SIR model
are unaltered in the presence of superspreader disorder, regardless of
the disorder parameters. 

\begin{figure}[!bp]
	\centering
	\includegraphics[width=0.99\linewidth]{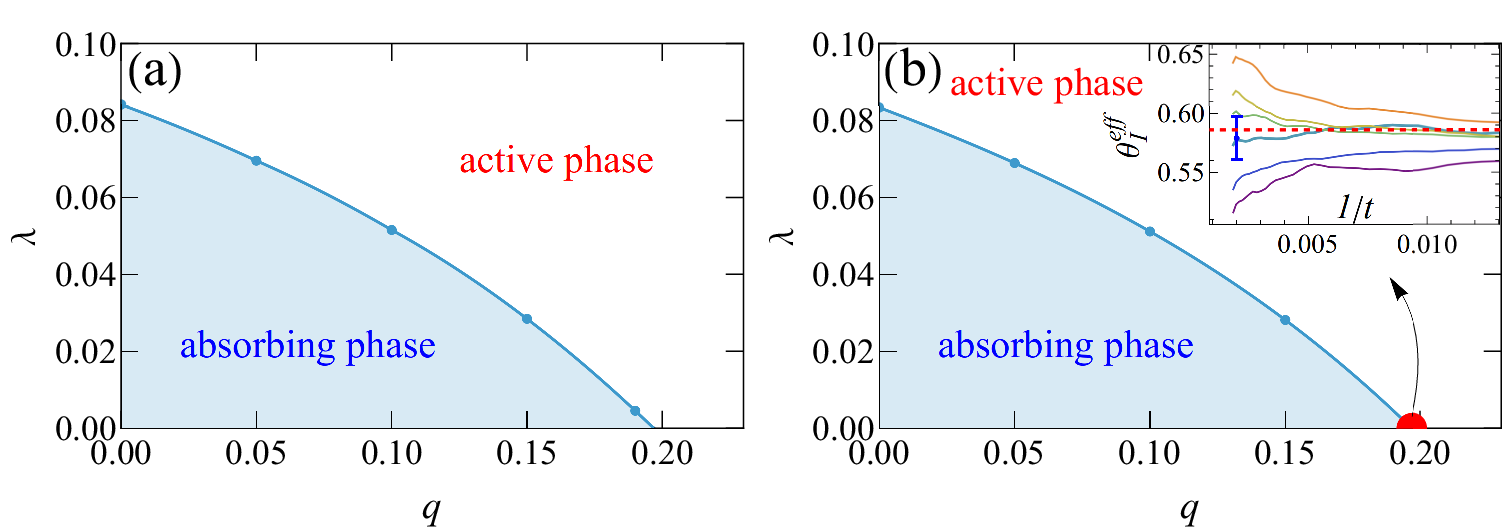}
	\caption{Phase diagrams of (a) Model I for $\nu_s=0.2$ and (b)
	Model II for $\nu_i=\nu=0.2$ in the $q$-$\lambda$ space, with
$l_n=4$. The red dot in (b) indicates a dynamical percolation
maintained purely by superspreaders, with $\lambda=0$ for normal
spreaders; the inset shows the asymptotic effective exponent
$\theta_{I}^{\mathrm{eff}}$ in the vicinity of $q_c$. Error bars for
the critical points are smaller than the data points.}
	\label{fig:phase}
\end{figure}

\begin{figure*}[!htbp]
	\centering
	\includegraphics[width=0.98\textwidth]{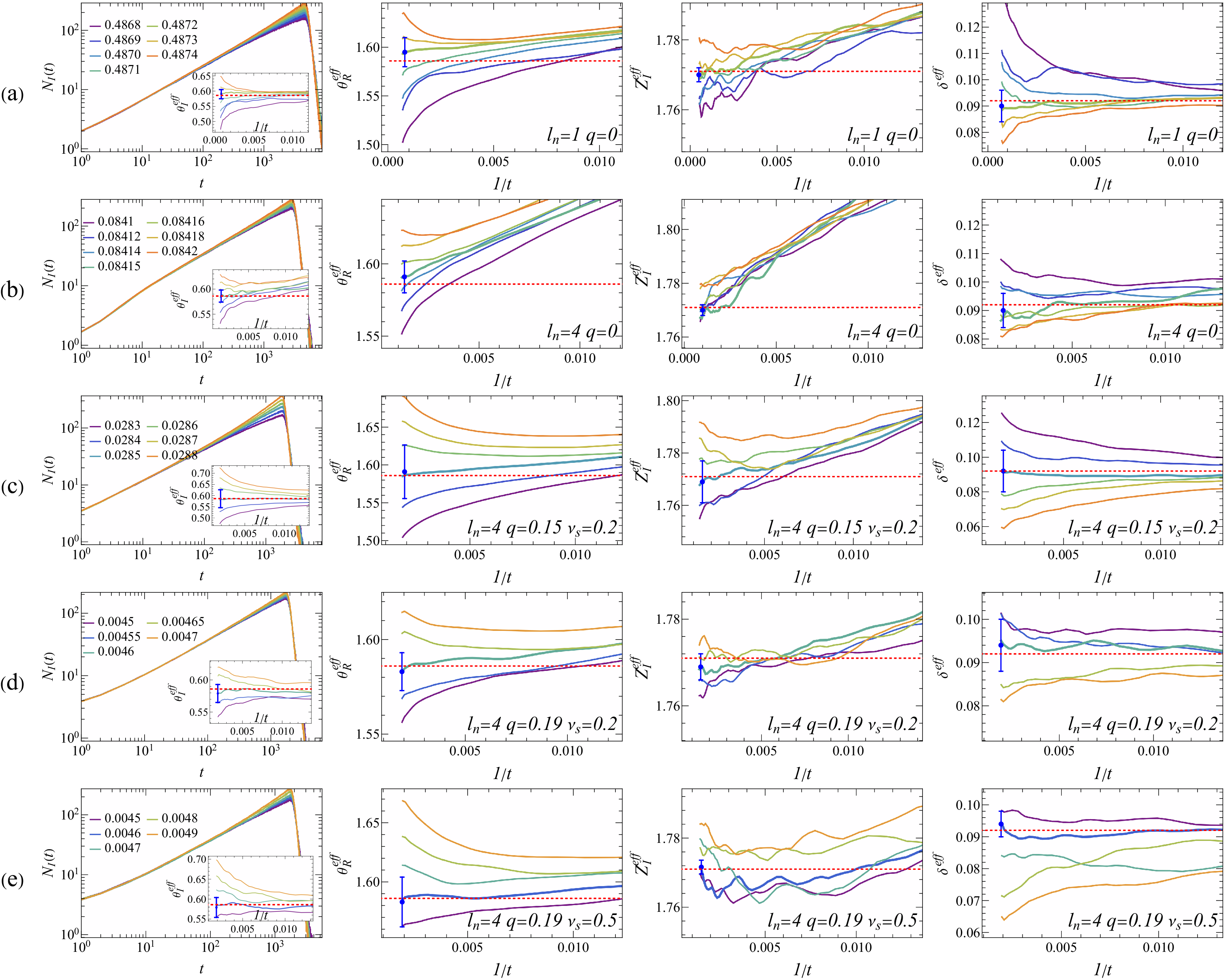}
        \caption{Each row shows, from left to right, the growth
	of $N_I(t)$ and the effective exponents
$\theta_I^{\mathrm{eff}}$ [insets in the $N_I(t)$ subfigures],
$\theta_R^{\mathrm{eff}}$, $Z_I^{\mathrm{eff}}$, and
$\delta^{\mathrm{eff}}$ vs.~$1/t$ in the vicinity of criticality for
Model I; cf.~Table~\ref{tab:exps} for the critical points. Rows (a)
and (b) show results for the clean SIR model ($q=0$) with respect to
$l_n=1$ and $l_n=4$; the remaining rows show results for the
disordered model with respect to the parameter sets (c) $l_n=4,
q=0.15, \nu_s=0.2$, (d) $l_n=4, q=0.19, \nu_s=0.2$, and (e) $l_n=4,
q=0.19, \nu_s=0.5$. The standard DIP exponent values are marked by the
horizontal dashed red lines. All results were averaged over $2\times
10^4$ independent disorder runs on an $L=4001$ square lattice.}
	\label{fig:proto1}
\end{figure*}

In finite systems, the seed simulation process goes on until reachable
$S$ individuals are depleted. To estimate the critical point $\tau_c$
for different models, we utilize the asymptotic scaling behavior
Eqs.~\eqref{eqs:exps}--\eqref{eqs:Rexps} to define the effective
exponent as the evolution of the local slope,
\begin{equation}
\theta_I^{\mathrm{eff}}=\left\lvert\frac{\ln\left[ N_I(t)/N_I(t/b) \right]}{\ln(b)}
\right\rvert,
	\label{eqs:eff}
\end{equation}
with $b>1$ \footnote{We used $b=1.2$ and applied a moving average to
smooth out local slope fluctuations.}. Similarly,
$\theta_R^{\mathrm{eff}}$, $\delta^{\mathrm{eff}}$, and
$Z_I^{\mathrm{eff}}$ can be defined with respect to $N_R(t)$,
$P_{\mathrm{sur}}(t)$, and $R_I^2(t)$. The transition point is then
estimated by identifying the $\tau$ value that renders
$\theta_I^{\mathrm{eff}}$ asymptotically stationary.

Without loss of generality, we choose $l_n=4$ for both Models I and
II. After estimating the critical points $\lambda_c(q)$ for different
$q$ values, we obtain the phase diagrams as shown in
Fig.~\ref{fig:phase}. For both Models I and II, $\lambda_c(q)$
decreases with increasing $q$, as involvement of more superspreaders
enhances the infection and lower the outbreak threshold. The critical
lines $\lambda_c(q)$ of the two models turn out to be very close. To
understand this remarkable proximity, we note that near criticality,
the normal transmission rate is driven to small values ($\lambda_c \ll
1$), leaving normal spreaders incapable of driving long-range epidemic
outbreaks regardless of their specific recovery rate setting. Instead,
the critical percolation backbone in both models is overwhelmingly
dominated by the persistent, highly infectious superspreaders
($\lambda_i = 1, \nu_s = 0.2$), making the global threshold nearly
invariant to changes in the recovery dynamics.

\begin{figure*}[!htbp]
	\centering
	\includegraphics[width=0.98\textwidth]{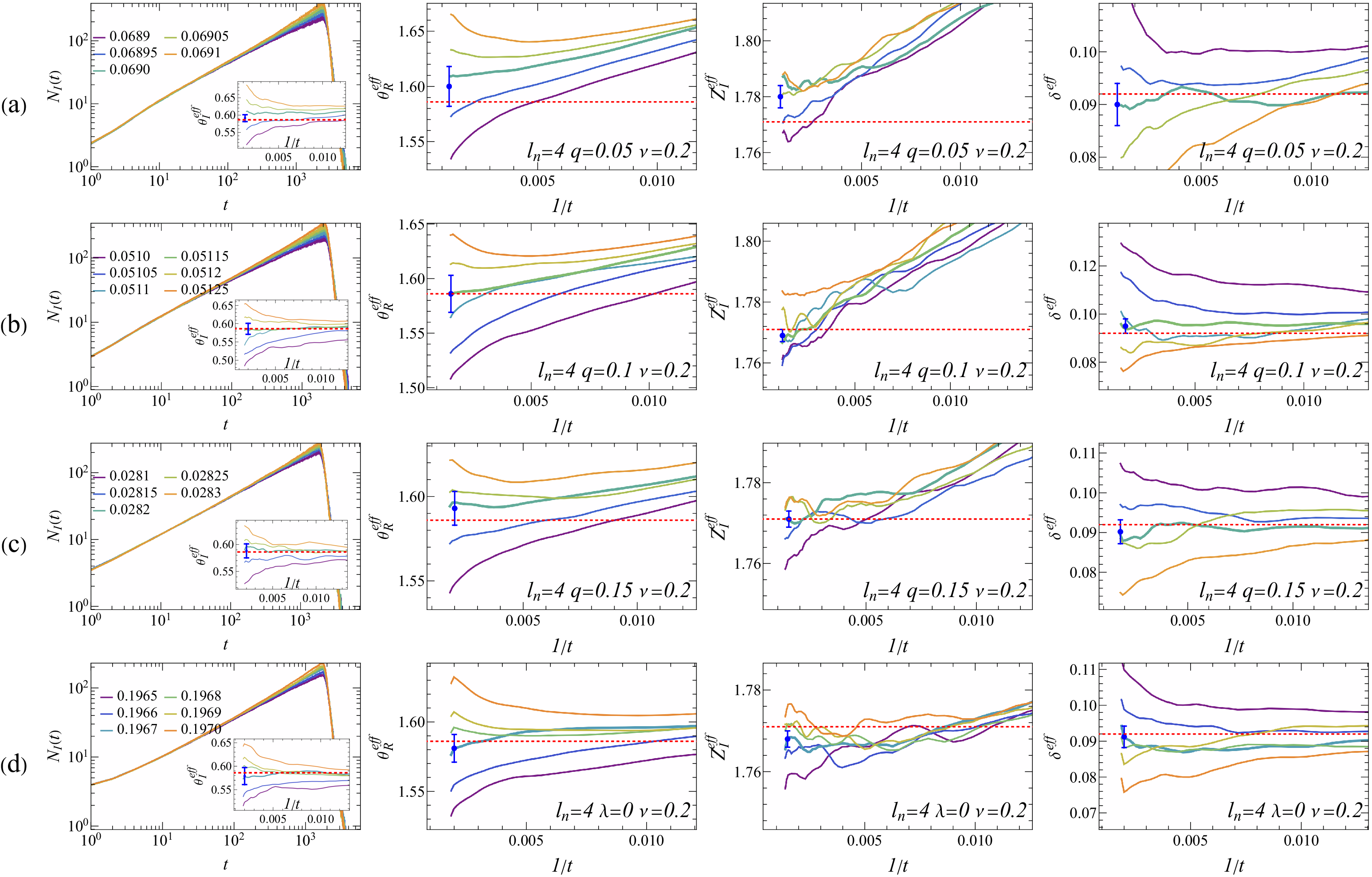}
	\caption{Each row shows, from left to right, the growth
	of $N_I(t)$ and the effective exponents
$\theta_I^{\mathrm{eff}}$ [insets in the $N_I(t)$ subfigures],
$\theta_R^{\mathrm{eff}}$, $Z_I^{\mathrm{eff}}$, and
$\delta^{\mathrm{eff}}$ vs.~$1/t$ in the vicinity of criticality for
Model II for parameter sets (a) $l_n=4, q=0.05, \nu=0.2$, (b) $l_n=4,
q=0.1, \nu=0.2$, (c) $l_n=4, q=0.15, \nu=0.2$, and (d) $l_n=4,
\lambda=0, \nu=0.2$, respectively; also cf.~Table~\ref{tab:exps} for
the critical points. The standard DIP exponent values are marked by
the horizontal dashed red lines. All results were averaged over
$2\times 10^4$ independent disorder runs on an $L=4001$ square
lattice.}
	\label{fig:proto2}
\end{figure*}

When the transition line $\lambda_c(q)$ is extrapolated to the
horizontal axis where normal spreaders become completely inactive
($\lambda = 0$), the critical line terminates at $q_c$ [as indicated
by the red dot in Fig.~\ref{fig:phase}(b)]. In this limit, the disease
cannot spread through normal individuals, so the spreading dynamics
occur entirely on the geometric backbone formed by the percolating
superspreader clusters.

Now we examine the critical properties of Model I along the critical
line. Figure~\ref{fig:proto1} shows the results for $N_I(t)$ and the
effective exponents $\theta_I^{\mathrm{eff}}$,
$\theta_R^{\mathrm{eff}}$, $Z_I^{\mathrm{eff}}$, and
$\delta^{\mathrm{eff}}$ of Model I in the vicinity of criticality for
various parameter settings. The evolution of $N_I(t)$ exemplifies that
the dynamical observables follow the scaling laws of
Eqs.~\eqref{eqs:exps} and \eqref{eqs:Rexps} in the asymptotic
long-time regime. As a baseline benchmark, Fig.~\ref{fig:proto1}(a)
shows the results for the standard SIR model on a two-dimensional
square lattice with nearest neighbors ($l_n=1$ and $q=0$). All the
estimated exponent values in the asymptotic long-time regime are,
within error margins, in accordance with those of the DIP values cited
in Sec.~\ref{subsec:algorithm} (indicated by the horizontal dashed red
lines).

In Fig.~\ref{fig:proto1}(b), we extend our analysis to an expanded
interaction neighborhood with $l_n = 4$ for the clean system ($q=0$).
The effective exponents $\theta_I^{\text{eff}}$,
$\theta_R^{\text{eff}}$, $Z_I^{\text{eff}}$, and $\delta^{\text{eff}}$
display excellent convergence toward the standard DIP universality
class values, except that the exponents exhibit a more pronounced
transient crossover before $1/t \to 0$. This confirms that expanding
the interaction range does not modify the asymptotic critical behavior
of the clean SIR model. Expanding the interaction neighborhood to
$l_n=4$ substantially increases the local coordination number
($N_n=20$), inducing extended mean-field-like transients at early
times that prolong the dynamics toward the asymptotic DIP fixed point.
In such cases, one should simulate the processes for a sufficiently
long time and take into account the crossover behavior while
estimating the exponents, to avoid spurious values.

When quenched bimodal superspreader disorder is introduced, the
resilience of the DIP fixed point is further tested. Rows (c)--(e) of
Fig.~\ref{fig:proto1} present the dynamical observables and effective
exponents for Model I with varying superspreader concentrations $q$
and recovery rates $\nu_s$. Despite the presence of persistent hot
spots where superspreaders remain active for extended periods ($\nu_s
= 0.2$ or $0.5$), the effective exponents in the asymptotic regime
remain entirely consistent with those of the clean DIP. In contrast to
the uniform clean expanded lattice, introducing quenched bimodal
disorder restricts spreading to a sparse superspreader backbone,
thereby suppressing the extended mean-field-like transient regime and
yielding a faster convergence toward the asymptotic DIP fixed point.

To explore whether uniform recovery rates among all spreaders alter
this behavior, Fig.~\ref{fig:proto2} displays the corresponding
results for Model II, where $\nu_i = \nu = 0.2$ is fixed across all
sites. Rows (a)--(c) show results for $l_n = 4$ with $q = 0.05, 0.1,$
and $0.15$, respectively, while row (d) illustrates the extreme limit
$\lambda = 0$ at $q = q_c \approx 0.1967(1)$, representing percolation
purely on the superspreader geometric backbone. It turns out that
$q_c$ matches, within error margins, the site-percolation threshold of
the square lattice with 1st--4th neighbors~\cite{koza2014,xun2021}.
Across all cases, the effective spreading and recovery exponents
$\theta_I^{\text{eff}}$, $\theta_R^{\text{eff}}$, $Z_I^{\text{eff}}$,
and $\delta^{\text{eff}}$ flow steadily toward the DIP fixed point
values in the asymptotic regime. As in Model I, a faster convergence
toward the DIP values is also observed as $q$ increases.

It is straightforward to verify that the above-measured critical
exponents satisfy the scaling relations \eqref{eqs:hyper} and
\eqref{eqs:thetaIR}, which give rise to two independent exponents,
say, $\theta_I$ and $Z$. On the other hand, it can be inferred from
field theory that the DIP universality class is fully accounted for by
three independent critical exponents \cite{janssen2005field}. To
further rigorously validate that both models reside in the DIP class,
Eq.~\eqref{eqs:NI} can be employed to obtain additional exponents
through scaling ansatzes. At criticality,
\begin{equation}
	N_I(L,t)=t^{\theta} \mathcal{N}(t/L^{z})\,
	\label{eqs:collapse1}
\end{equation}
permits an alternative confirmation of $Z=2/z$. Moreover, in the
vicinity of criticality for a fixed system size,
\begin{equation}
	N_I(\Delta,t)=t^{\theta} \mathscr{N}(\Delta^{\nu_{\parallel}}t)\,
	\label{eqs:collapse2}
\end{equation}
gives rise to the third independent exponent $\nu_{\parallel}$. 

\begin{figure}[!tbp]
	\centering
	\includegraphics[width=0.48\textwidth]{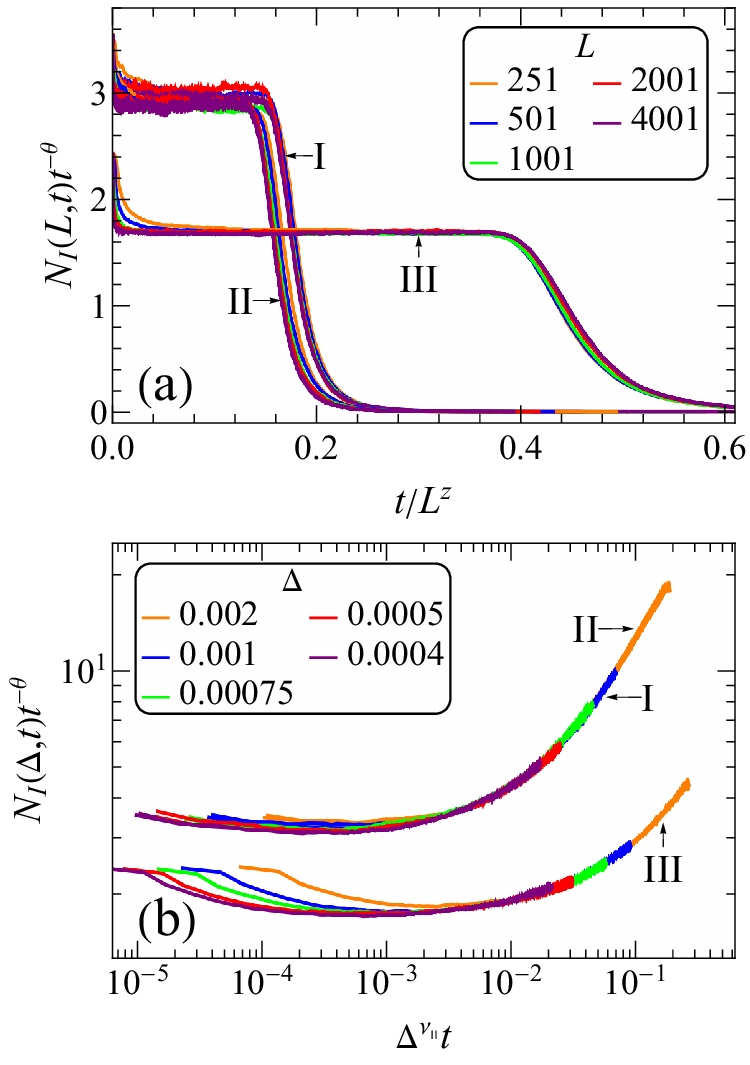}
	\caption{Data collapse results for (a) Eq.~\eqref{eqs:collapse1} and (b) Eq.~\eqref{eqs:collapse2} with respect to Model I ($l_n=4, q=0.15, \nu_s=0.2$), Model II ($l_n=4, q=0.15, \nu=0.2$), and Model III ($l_n=1, D=25, \nu=0.5$). All results were averaged over $2\times 10^4$ independent disordered runs. Simulations for (b) were performed on an $L=4001$ square lattice.}
	\label{fig:collapse}
\end{figure}

Figure~\ref{fig:collapse} presents the data collapse results for both
Model I ($l_n = 4, q = 0.15, \nu_s = 0.2$) and Model II ($l_n = 4, q =
0.15, \nu = 0.2$). By employing the finite-size scaling form of
Eq.~\eqref{eqs:collapse1} across various lattice sizes $L$ ranging
from $L = 251$ to $4001$ [Fig.~\ref{fig:collapse}(a)], and the
temporal scaling collapse near criticality via
Eq.~\eqref{eqs:collapse2} for different distances to criticality
$\Delta$ [Fig.~\ref{fig:collapse}(b)], all simulation datasets
collapse remarkably well onto universal scaling curves. Here, by
fitting all the datasets for different $L$s (and $\Delta$s) with a
10th-order polynomial, the best estimates for $Z=2/z$ and
$\nu_{\parallel}$ were obtained by minimizing the sum of squared
errors. From Fig.~\ref{fig:collapse}(a), we extract $Z\approx
1.764(8)$ for Model I and $Z\approx 1.744(2)$ for Model II; both are
close to the DIP value and those we have obtained in
Figs.~\ref{fig:proto1} and \ref{fig:proto2}. Similarly, from
Fig.~\ref{fig:collapse}(b), we have $\nu_{\parallel}\approx 1.47(2)$
for Model I and $\nu_{\parallel}\approx 1.46(4)$ for Model II, also
in good agreement with the DIP value $\nu_\parallel=1.506$
\cite{munoz1999}.

Collecting all the estimated exponent values in Table~\ref{tab:exps},
including those that were not shown in the figures, we see that the
critical exponents of both Model I and Model II fall into those of the
DIP class within error margins, irrespective of the quenched
superspreader disorder. Even though the exponents estimated through
data collapses show slightly larger deviations from the DIP values
since the data collapse technique is prone to systematic errors, the
robust data collapses of the scaling functions further confirm that
the critical properties of the SIR model remain unaltered by
superspreader heterogeneities.

\section{Extreme power-law disorder and crossover dynamics \label{sec:4}}
\begin{figure*}
	\centering
	\includegraphics[width=0.96\textwidth]{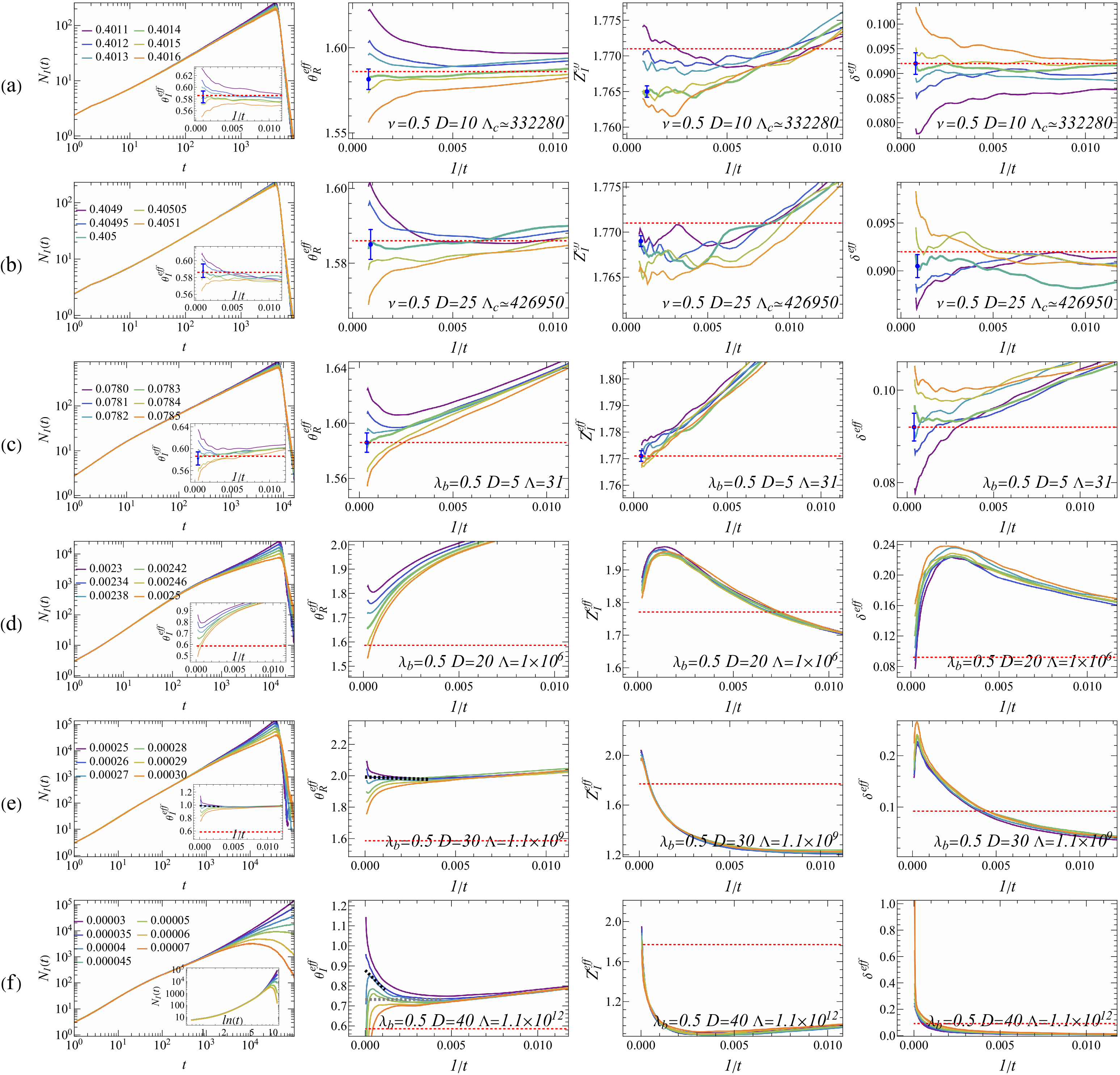}
	\caption{Each row shows, from left to right, the growth
	of $N_I(t)$ and the effective exponents
$\theta_I^{\mathrm{eff}}$ [insets in the $N_I(t)$ subfigures],
$\theta_R^{\mathrm{eff}}$, $Z_I^{\mathrm{eff}}$, and
$\delta^{\mathrm{eff}}$ vs.~$1/t$ in the vicinity of criticality for
Models III [rows (a)--(b)] and IV [rows (c)--(f)] for parameter sets
(a) $l_n=1, \nu=0.5, D=10$, (b) $l_n=1, \nu=0.5, D=25$, (c) $l_n=1,
\lambda_b=0.5, D=5$, (d) $l_n=1, \lambda_b=0.5, D=20$, (e) $l_n=1,
\lambda_b=0.5, D=30$, and (f) $l_n=1, \lambda_b=0.5, D=40$,
respectively; cf.~Table~\ref{tab:exps} for the critical points. In row
(f), the inset of the first panel displays $N_I(t)$ vs.~$\ln(t)$ on
double-logarithmic scales, and the second panel shows an enlarged view
of $\theta_I^{\mathrm{eff}}$ instead of $\theta_R^{\mathrm{eff}}$. The
dotted black lines in rows (e) and (f) and the dotted gray line in row
(f) are guides to the eye for the transient trends discussed in the
text. The standard DIP exponent values are marked by the horizontal
dashed red lines. All results were averaged over $2\times 10^4$
independent disorder runs. (a)--(b) were simulated on an $L=4001$
square lattice; (c)--(f) were simulated on an $L=6001$ square
lattice.}
	\label{fig:proto3}
\end{figure*}

In this section, we show that the DIP critical behavior is equally
robust against power-law distributed transmission rates of enormous
broadness. Only when the critical recovery rate is driven to
vanishingly small values, a long-lived, disorder-dominated transient
emerges, which crosses over to the asymptotic DIP scaling at a
timescale that grows exponentially with the disorder parameter $D$.

\subsection{Mapping to site percolation}
Figure~\ref{fig:proto3} displays the spreading dynamics of Model III
[rows (a)--(b)] and Model IV [rows (c)--(f)] in the vicinity of their
respective critical points. For Model III with $D=10$ and $D=25$, the
critical disorder strengths $\Lambda_c\approx 3.3\times 10^5$ and
$4.3\times 10^5$ exceed any conventional weak disorder by many orders
of magnitude. Nevertheless, as shown in Figs.~\ref{fig:proto3}(a) and
(b), all the effective exponents $\theta_I^{\mathrm{eff}}$,
$\theta_R^{\mathrm{eff}}$, $Z_I^{\mathrm{eff}}$, and
$\delta^{\mathrm{eff}}$ quickly settle down to the DIP values, with
corrections to scaling that are hardly stronger than those of the
clean nearest-neighbor model [cf.~Fig.~\ref{fig:proto1}(a)]. Likewise,
the effective exponents of Model IV with $D=5$ ($\Lambda=31$) converge
to the DIP values [Fig.~\ref{fig:proto3}(c)], although
$\theta_R^{\mathrm{eff}}$ and $Z_I^{\mathrm{eff}}$ approach them from
above somewhat more slowly.

To understand why the DIP fixed point survives such extreme
heterogeneities, it is instructive to map the eventual outbreak onto a
percolation problem as in the clean case. Assuming that an infected
individual $i$ is still active in step $k$ and a neighbor $j$ is to be
infected in step $k$, with the first $k-1$ infection attempts failed,
then summing over $k$ gives the transmissibility
\begin{equation}
	T_i=\sum_{k=1}^{\infty}(1-\nu_i)^{k-1}(1-\lambda_i)^{k-1}\lambda_i=\frac{\lambda_i}{\lambda_i + \nu_i(1 - \lambda_i)}\,,
\label{eqs:transmis}
\end{equation}
i.e., the probability that $i$ infects a given neighbor before it
recovers. Since the infection attempts and the recovery compete during
the infectious period, $T_i$ increases monotonically with $\lambda_i$
and decreases with $\nu_i$, and plays the role of the occupation
probability of the bonds emanating from
$i$~\cite{newman2002b,kenah2007}. Moreover, the bonds emanating from
the same site are correlated through the common $T_i$. These
correlations are strictly local, so that the static critical behavior
remains that of ordinary percolation, in accordance with the Harris
criterion.

\begin{figure}[!tbp]
	\centering
	\includegraphics[width=0.48\textwidth]{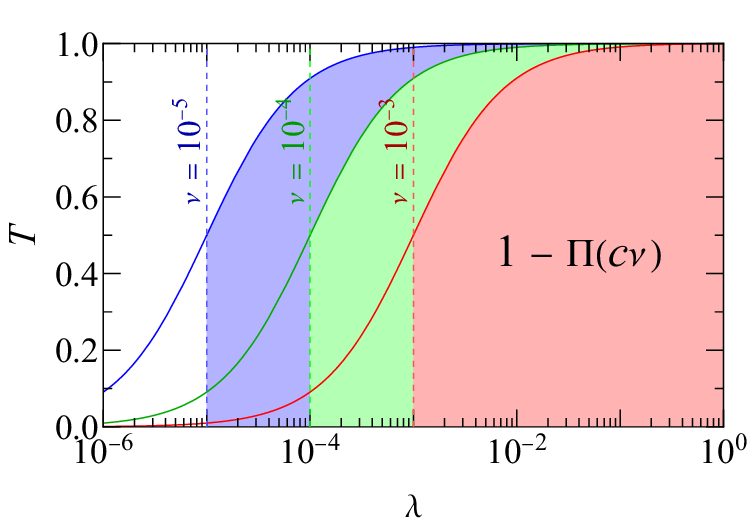}
	\caption{Transmissibility $T$ of Eq.~\eqref{eqs:transmis}
	vs.~$\lambda$ for $\nu=10^{-5}$, $10^{-4}$, and $10^{-3}$. The
shaded regions to the right of the dashed lines $\lambda=c\,\nu$ (here
$c=1$) mark the transmitters, whose fraction is $1-\Pi(c\,\nu)$.}
	\label{fig:transmit}
\end{figure}

This picture becomes particularly transparent in the strong-disorder
limit. For large $D$, $\ln \lambda_i$ is spread over an interval of
width $\propto D$, with the majority of $\lambda_i$ concentrated
either near $\lambda_i=1$ ($T_i=1$) or near $\lambda_i=0$ ($T_i=0$);
cf.~Fig.~\ref{fig:powdisorder}(a). The infected individuals are thus
effectively either ``transmitters'' ($T_i \approx 1$) or ``dead ends''
($T_i \approx 0$), and the outbreak reduces to site percolation of the
transmitters, with the threshold $p_c^{\mathrm{s}} \approx 0.592746$
on the square lattice~\cite{newman2000}. For Model III, infection
rates $\lambda_i \approx 1$ are only drawn from the upper branch of
Eq.~\eqref{eq:powdisorder}, which occurs with probability
$\mathrm{Pr}(\text{transmitter})=1-\lambda_b$. Hence, by demanding
$\mathrm{Pr}(\text{transmitter})=p_c^{\mathrm{s}}$, the critical point
should approach $\lambda_{bc} \to 1-p_c^{\mathrm{s}} \approx 0.4073$
as $D \to \infty$, in agreement with the estimates
$\lambda_{bc}=0.4013(1)$ and $0.40500(5)$ for $D=10$ and $D=25$
(Table~\ref{tab:exps}), respectively. For Model IV with
$\lambda_b=1/2$ and small $\nu$, the transmitters are those
individuals with $\lambda_i \gtrsim c\,\nu$, where $c=O(1)$ is a
constant to absorb the details. As illustrated in
Fig.~\ref{fig:transmit}, $T_i$ rises steeply from $0$ to $1$ around
$\lambda_i \approx \nu$, so that the individuals with $\lambda_i >
c\,\nu$ (shaded regions) act as transmitters, which occur with
probability $1-\Pi(c\,\nu)$. By noting that
$\Pi(c\,\nu)=\frac{1}{2}(2c\nu)^{1/D}$ for $c\nu< \lambda_b$, the
criticality condition $1-\Pi(c\,\nu_c)=p_c^{\mathrm{s}}$ then gives
\begin{equation}
	\nu_c =\frac{1}{2c} \left[2\left(1-p_c^{\mathrm{s}}\right)\right]^{D} = \frac{1}{2c} e^{-0.2052D}\,.
	\label{eqs:nucD}
\end{equation}
Hence, $\nu_c$ decreases exponentially with $D$ and becomes
vanishingly small for large $D$. Indeed, inserting the critical points
from Table~\ref{tab:exps} yields $\ln[\nu_c(20)/\nu_c(30)] \approx
2.12$ and $\ln[\nu_c(30)/\nu_c(40)] \approx 2.05$, in remarkable
agreement with the value $10 \times 0.2052 \approx 2.05$ predicted by
Eq.~\eqref{eqs:nucD}.

Although the critical points of the two models can be well accounted
for by the above percolation picture, the apparent dynamics of Model
IV exhibit several peculiarities that drastically deviate from those 
of Model III and typical percolation processes. As shown in
Figs.~\ref{fig:proto3}(d)--(f) for $D=20$, $30$, and $40$ ($\Lambda
\approx 10^6$, $10^9$, and $10^{12}$), with $\nu_c\approx 2.4\times
10^{-3}$, $3 \times 10^{-4}$, and $3.8 \times 10^{-5}$, respectively,
several common features can be identified: (i)
$\theta_I^{\mathrm{eff}}$ stays well above the DIP value: it stays at
$\theta_I^{\mathrm{eff}} \approx 1$ over the entire time window in
Fig.~\ref{fig:proto3}(e), whereas in Fig.~\ref{fig:proto3}(f) it
displays a transient shallow plateau at $\theta_I^{\mathrm{eff}}
\approx 0.73$ for $t \approx 200$--$1000$ (dotted gray line), followed
by an upturn (dotted black line) that extrapolates to
$\theta_I^{\mathrm{eff}}\approx 0.88$; meanwhile,
$\theta_R^{\mathrm{eff}} \approx \theta_I^{\mathrm{eff}}+1$ holds
trivially throughout. (ii) $Z_I^{\mathrm{eff}}$ starts far below the
DIP value [$Z_I^{\mathrm{eff}} \approx 1.2$ in (e) and $\approx 1.0$
in (f) at $t \approx 10^2$] and overshoots to $Z_I^{\mathrm{eff}}
\approx 2$ around and beyond $t \approx 1/\nu_c$. (iii) For $t \ll
1/\nu_c$, $\delta^{\mathrm{eff}}$ is close to zero [especially for
Figs.~\ref{fig:proto3}(e) and (f)], but it subsequently rises to a
maximum $\delta^{\mathrm{eff}} \approx 0.22$--$0.25$ at $t \approx
1/\nu_c$, i.e., at $t \approx 400$ in Fig.~\ref{fig:proto3}(d) and at
$t \approx 3\times 10^3$ in Fig.~\ref{fig:proto3}(e); for $D=40$, the
corresponding rise only sets in at the very end of the time window.
Only in Fig.~\ref{fig:proto3}(d), where the time range extends to $t
\approx 10/\nu_c$, do the effective exponents veer back toward the DIP
values.

It is tempting to interpret the above-observed exponents
$\theta_I^{\mathrm{eff}}\approx 1$, $\theta_I^{\mathrm{eff}} \approx
0.88$, and $\theta_I^{\mathrm{eff}} \approx 0.73$ as manifestations of
novel fixed points and the peculiar dynamics as a crossover between
different fixed points. In particular, $\theta_I^{\mathrm{eff}}\approx
1$ seems to be identical to the corresponding exponent for the fixed
point of the active phase, which gives
$\theta_I=d-1=1$~\cite{odor2021}, while $\theta_I^{\mathrm{eff}}
\approx 0.88$ may be an indication of an IRFP. However, according to
the activated IRFP scaling \eqref{eqs:logexps}, all the effective
exponents should continuously decrease toward zero, while $N_I(t)$
plotted against $\ln(t)$ on double-logarithmic scales should approach
a straight line. Neither is observed: $\theta_I^{\mathrm{eff}}$ stays
well above the DIP value, and the $N_I(t)$ curves in the inset of
Fig.~\ref{fig:proto3}(f) display a pronounced upward curvature.

\subsection{Crossover from SI-like transient dynamics}
By noting the important role of the timescale $1/\nu_c$, all these
perplexing observations can be understood in terms of a single
crossover timescale $t_\times \sim 1/\nu_c$. For $t \ll t_\times$,
barely any infected individual has recovered, so that the process
reduces to a susceptible-infected (SI) process on the disordered
lattice. We now check whether this SI regime leads to any
fixed-point-like behavior. Since $\nu_c$ vanishes exponentially with
$D$ according to Eq.~\eqref{eqs:nucD}, and the transmitters comprise
all the individuals with $\lambda_i \gtrsim \nu_c$, their transmission
delays $\tau_i \sim 1/\lambda_i$ are then spread over $1 \lesssim
\tau_i \lesssim 1/\nu_c$ with an extremely broad distribution
\begin{equation}
	P(\tau_i>\tau)=\Pi(1/\tau)=\frac{1}{2}\left(\frac{2}{\tau}\right)^{1/D}\,,
	\label{eqs:delay}
\end{equation}
which is cut off only by the recovery at $\tau \sim 1/\nu_c$. Owing to
this extremely broad delay distribution, the arrival time of the
infection at a given site is dominated by the single largest delay
along the optimal path rather than by the sum of all the
delays~\cite{cieplak1994,porto1997}. Consequently, the infected
cluster at time $t<t_\times$ is essentially the site-percolation
cluster consisting of individuals with $\lambda_i \gtrsim 1/t$
connected to the seed, giving rise to the time-dependent occupation
probability
\begin{equation}
	p(t) \simeq 1-\Pi(1/t)=1-\frac{1}{2}\left(\frac{2}{t}\right)^{1/D}\,.
	\label{eqs:pt}
\end{equation}
Since the transmitters should percolate at the recovery timescale,
$p(t)$ approaches $p_c^{\mathrm{s}}$ from below as $t \to t_\times$.
The pre-crossover regime thus corresponds to an effective site
percolation in the subcritical regime, with a typical cluster
extension
\begin{IEEEeqnarray}{rCl}
        \xi(t) &\sim & \left[p_c^{\mathrm{s}}-p(t)\right]^{-\nu_{\perp}} \sim \left[p(t_\times)-p(t)\right]^{-\nu_{\perp}} \nonumber \\
	&\sim & \Big\{\frac{1}{2}\left[ e^{\ln(2/t)/D}- e^{\ln(2/t_\times)/D} \right]\Big\}^{-\nu_{\perp}} \nonumber \\
	       &\sim & \left[\frac{D}{\ln(t_\times/t)}\right]^{\nu_{\perp}}\,,
	\label{eqs:xit}
\end{IEEEeqnarray}
which grows logarithmically, rather than algebraically, in time [for
$\ln(t_\times/t) \ll D$]. The effective exponents in this regime are
therefore not controlled by any fixed point, but depend on both $D$
and $t$.

\begin{figure}[!tbp]
	\centering
	\includegraphics[width=0.48\textwidth]{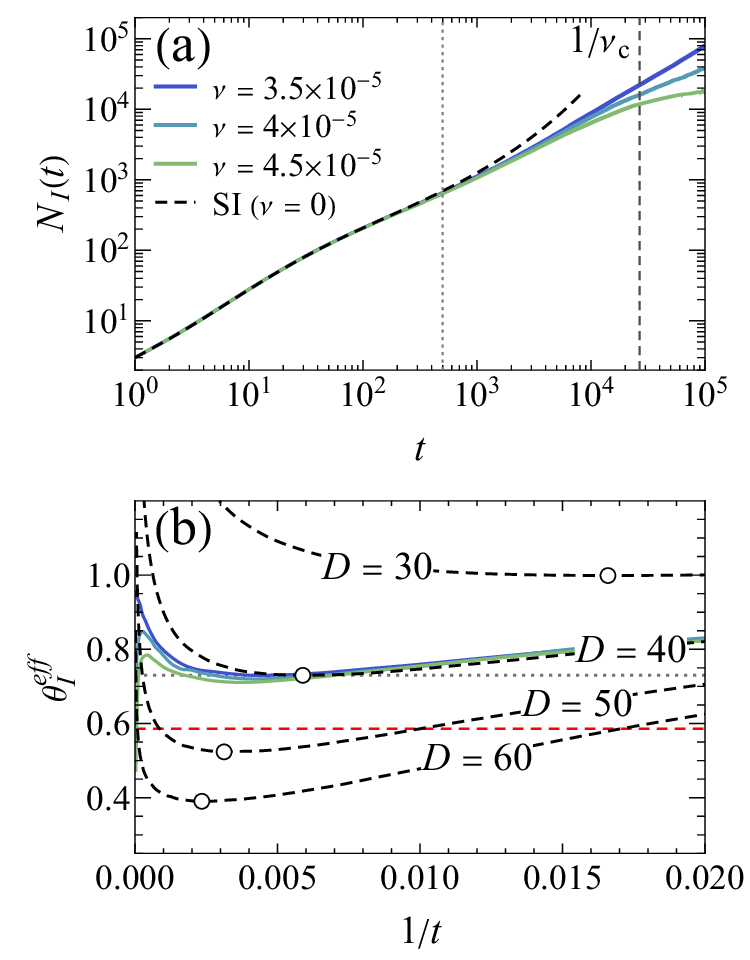}
	\caption{Recovery-free (SI) limit of Model IV ($l_n=1$,
	$\lambda_b=0.5$). (a) $N_I(t)$ of the SIR process with $D=40$
[data of Fig.~\ref{fig:proto3}(f)] and of the SI process with the same
$D$ ($\nu=0$, dashed line); the vertical dotted and dashed lines mark
$t=500$ and $t=1/\nu_c$, respectively. (b) $\theta_I^{\mathrm{eff}}$
vs.~$1/t$ of the SIR process with $D=40$ (solid lines) and of the SI
process with $D=30$--$60$ (dashed lines, minima marked by circles).
The dashed red and dotted gray lines mark the DIP value and
$\theta_I^{\mathrm{eff}}=0.73$. The SI results in (b) were averaged
over $4 \times 10^6$ independent disorder runs.}
	\label{fig:SIcheck}
\end{figure}

Since recoveries are rare for $t<t_\times$, this SI-like regime fully
elucidates the plateau exponents $\theta_I^{\mathrm{eff}}\approx 1$ in
Fig.~\ref{fig:proto3}(e) and $\theta_I^{\mathrm{eff}}\approx 0.73$ in
Fig.~\ref{fig:proto3}(f). In Fig.~\ref{fig:SIcheck}, we compare Model
IV ($D=40$) with additional simulations of the recovery-free limit
$\nu=0$ with the same disorder (and a few other values of $D$). The
pure SI process reproduces $N_I(t)$ of Fig.~\ref{fig:proto3}(f) up to
$t \approx 5\times 10^2$ [Fig.~\ref{fig:SIcheck}(a)], including the
onset of the plateau $\theta_I^{\mathrm{eff}} \approx 0.73$
[Fig.~\ref{fig:SIcheck}(b)]. Furthermore, the minimum of
$\theta_I^{\mathrm{eff}}$ (circles) decreases continuously with $D$,
from $\theta_I^{\mathrm{eff}} \approx 1.0$ for $D=30$ through $0.73$
($D=40$) and $0.52$ ($D=50$) to $0.39$ for $D=60$. Upon approaching
$t_\times$, $p(t) \to p_c^{\mathrm{s}}$, the clusters of transmitters
merge, and the SI growth accelerates; without recovery,
$\theta_I^{\mathrm{eff}}$ would keep increasing toward the value
$\theta_I = d = 2$ of compact SI growth~\cite{janssen2005field};
cf.~the SI curves in Fig.~\ref{fig:SIcheck}(b). It is the onset of
recoveries at $t \sim t_\times$ that terminates this acceleration. As
$t_\times\sim 1/\nu_c$ increases exponentially with $D$, we see that
the time window of the SI-like dynamics widens with increasing $D$ in
Figs.~\ref{fig:proto3}(d)--(f).

\begin{table*}[!t]
\centering
	\setlength{\tabcolsep}{0.3em}
	\sisetup{table-format=1.7}
	\caption{Critical exponents of the DIP
		\cite{grassberger1983,munoz1999,souza2011} and the
		four models for various parameter settings
\protect\footnote{Uncertainties in the last digits were estimated from the
effective exponents for the spreading exponents and from fitting errors
for $\nu_{\parallel}$. For Model IV with $D\ge 20$, the critical points are
tentative estimates, and the asymptotic exponents (marked by ``/'') could
not be determined, as the crossover to the asymptotic scaling regime is not
completed within the accessible time scale; see Sec.~\ref{sec:4}.}.}
        \begin{tabularx}{\textwidth}{clr@{\ensuremath{\;\approx\;}}l S S S S S}
		\toprule
		$\text{Model}$ & \multicolumn{1}{c}{Parameters} & \multicolumn{2}{c}{$\tau_c$} & {$\theta_I$} & {$\theta_R$} & {$\delta$} &
		{$Z$} & {$\nu_\parallel$} \\
                \midrule
		DIP & \multicolumn{1}{c}{$-$} & \multicolumn{2}{c}{$-$} & 0.586 & 1.586 & 0.092 &
		1.771 & 1.5057 \\
                \midrule
        	\multirow{7}{*}{I} & {$l_n=1, q=0$} & {$\lambda_c$} & 0.4872(1) & 0.590(15) & 1.595(15) & 0.090(6) &
		1.770(2) & {$-$} \\
	          & {$l_n=4, q=0$} & {$\lambda_c$} & 0.08415(1) & 0.586(12) & 1.591(11) &
		0.090(6) & 1.770(2) & {$-$}  \\
                  & {$l_n=4, q=0.05, \nu_s=0.2$} & {$\lambda_c$} & 0.06965(5) & 0.589(20) & 1.596(20) &
		0.087(6) & 1.771(4) & {$-$} \\
		  & {$l_n=4, q=0.1, \nu_s=0.2$} & {$\lambda_c$} & 0.05165(5) & 0.590(10) & 1.590(10) &
		0.094(8) & 1.771(3) & {$-$} \\
               	  & {$l_n=4, q=0.15, \nu_s=0.2$} & {$\lambda_c$} & 0.0285(1) & 0.586(40) & 1.591(35) &
		0.092(12) & 1.769(8) & 1.47(2) \\
	          & {$l_n=4, q=0.19, \nu_s=0.2$} & {$\lambda_c$} & 0.00460(5) & 0.579(14) & 1.583(10) &
		0.094(6) & 1.769(3) & {$-$} \\
	          & {$l_n=4, q=0.19, \nu_s=0.5$} & {$\lambda_c$} & 0.0046(1) & 0.579(25) & 1.585(21) &
		0.094(4) & 1.772(2) & {$-$} \\
		\midrule
	        \multirow{5}{*}{II} & {$l_n=4, q=0, \nu=0.2$} & {$\lambda_c$} & 0.08342(2) & 0.59(1) & 1.59(1) & 0.090(3) &
		1.773(2) & {$-$} \\
		  & {$l_n=4, q=0.05, \nu=0.2$} & {$\lambda_c$} & 0.06900(5) & 0.591(10) & 1.60(2) &
		0.090(4) & 1.780(4) & {$-$}  \\
	          & {$l_n=4, q=0.1, \nu=0.2$} & {$\lambda_c$} & 0.05115(5) & 0.586(15) & 1.586(17) &
		0.095(3) & 1.769(2) & {$-$}  \\
	          & {$l_n=4, q=0.15, \nu=0.2$} & {$\lambda_c$} & 0.02820(5) & 0.588(13) & 1.593(10) &
		0.090(3) & 1.771(2) & 1.46(4) \\
	          & {$l_n=4, \lambda=0, \nu=0.2$} & {$q_c$} & 0.1967(1) & 0.579(18) & 1.581(10) &
		0.091(3) & 1.768(2) & {$-$} \\
		\midrule
	        \multirow{2}{*}{III} & {$l_n=1, \nu=0.5, D=10, \Lambda_c\approx 3\times 10^{5}$} & {$\lambda_{bc}$} &  0.4013(1) & 0.584(10) & 1.582(6) & 0.092(2) &
		1.765(1) & {$-$} \\
		  & {$l_n=1, \nu=0.5, D=25, \Lambda_c\approx 4\times 10^5$} & {$\lambda_{bc}$} & 0.40500(5) & 0.588(8) & 1.585(4) &
		0.0905(12) & 1.769(6) & 1.54(5)  \\
		\midrule
		\multirow{4}{*}{IV} & {$l_n=1, \lambda_b=0.5, D=5, \Lambda=31$} & {$\nu_c$} & 0.0783(1) & 0.582(12) & 1.584(7) &
		0.092(3) & 1.771(2) & {$-$} \\
		  & {$l_n=1, \lambda_b=0.5, D=20, \Lambda=1\times 10^6$} & {$\nu_c$} & 0.00242(4) & / & / &
		/ & / & / \\
		  & {$l_n=1, \lambda_b=0.5, D=30, \Lambda=1.1\times 10^9$} & {$\nu_c$} & 0.00029(1) & / & / &
		/ & / & / \\
		  & {$l_n=1, \lambda_b=0.5, D=40, \Lambda=1.1\times 10^{12}$} & {$\nu_c$} & 0.0000375(25) & / & / &
		/ & / & / \\
		\bottomrule
        \end{tabularx}
 \label{tab:exps}
\end{table*}

Hence, this picture calls for caution in interpreting the transient
plateaus of the effective exponents as indications of novel fixed
points. First, although $\theta_I^{\mathrm{eff}} \approx 1$ in
Fig.~\ref{fig:proto3}(e) coincides with the value $\theta_I = d-1=1$
of the active phase of the two-dimensional SIR model, it arises from
the $D$-dependent pre-crossover growth, which happens to yield
$\theta_I^{\mathrm{eff}} \approx 1$ for $D=30$, smoothly joined by the
crossover, rather than from an active fixed point. Second, the plateau
$\theta_I^{\mathrm{eff}} \approx 0.73$ in Fig.~\ref{fig:proto3}(f) is
reproduced by the disordered SI process, and its value drifts with
$D$. Third, the extrapolated exponent $\theta_I^{\mathrm{eff}}\approx
0.88$ in Fig.~\ref{fig:proto3}(f) merely reflects the accelerated SI
growth as $p(t)\to p_c^{\mathrm{s}}$, which is a side effect of this
long crossover and is \textit{not} indicative of an IRFP. Instead of
an intricate crossover among three fixed points, Model IV hence is
consistent with a single, though drastically prolonged, crossover from
a nonuniversal, disorder-dominated SI-like transient to the DIP fixed
point. For $t\ll t_\times$, the SI-like nature easily maintains a
surviving system, so that $\delta^{\mathrm{eff}}$ is close to zero. At
$t \sim t_\times$, infected individuals start to recover in large
numbers. This results in the sudden drop of $P_{\mathrm{sur}}(t)$,
leading to the pronounced peak of $\delta^{\mathrm{eff}}$ at $t
\approx 1/\nu_c$ in Figs.~\ref{fig:proto3}(d) and (e). Concomitantly,
as the smaller clusters that go extinct are removed from the average
over surviving runs, $R_I^2(t)$ becomes dominated by large,
still-expanding clusters, so that $Z_I^{\mathrm{eff}}$ overshoots to
$\approx 2$. For $t\gg t_{\times}$, the competing effects of
infections and recoveries drive the large-scale dynamics back to that
of the DIP, as signified by the late-time, albeit limited, tails of
$Z_I^{\mathrm{eff}}$ and $\delta^{\mathrm{eff}}$ in
Figs.~\ref{fig:proto3}(d) and (f). However, since $t_\times \sim
1/\nu_c$ grows exponentially with $D$, the asymptotic DIP regime is
only barely reached for $D=20$ and lies beyond the accessible time
window for $D \gtrsim 30$. This is why the asymptotic exponents for $D
\ge 20$ are left undetermined in Table~\ref{tab:exps}. Such an
exponentially prolonged crossover is reminiscent of the
disorder-induced crossover effects at quantum critical
points~\cite{carlon2001}. It also demonstrates how long crossovers in
disordered SIR models can produce intermediate effective exponents in
finite time and size scales that may be mistaken for asymptotic
ones~\cite{ruslan2022,ferraz2024}.

Now we remark on why Model III and Model IV behave so differently in
spite of comparably large values of $\Lambda$. In Model III, the
dynamics is dominated by transmitters $\lambda_i \approx 1$ ($T_i
\approx 1$), so that an extreme broadness $\Lambda$ merely amounts to
a random site dilution (i.e.,~$T_i\approx 0$ if $T_i\not\approx 1$)
with nearly homogeneous transmission delays. This explains the fast
convergence toward the DIP in Figs.~\ref{fig:proto3}(a) and (b). In
contrast, Model IV is controlled by the broad transmission delays
given by Eq.~\eqref{eqs:delay}. The effective strength of disorder is
thus not measured by $\Lambda$, but rather by the temporal
heterogeneity of the transmission process, which leads to the long
crossover.

For Model III, the data collapses with $D=25$ and $\nu=0.5$ in
Fig.~\ref{fig:collapse} further corroborate the DIP scaling, both at
criticality and off criticality. In Fig.~\ref{fig:collapse}(a), the
$N_I(L,t)t^{-\theta}$ curves for $L=251$ to $4001$ collapse onto a
single scaling function of $t/L^z$, with $Z=2/z\approx 1.790(2)$.
Compared with Models I and II, the plateau of $N_I(L,t)t^{-\theta}$ is
lower and the finite-size cutoff sets in at a larger value $t/L^z
\approx 0.4$. In Fig.~\ref{fig:collapse}(b), the off-critical data for
$\Delta$ ranging from $4\times 10^{-4}$ to $2\times 10^{-3}$ collapse
according to Eq.~\eqref{eqs:collapse2} with $\nu_{\parallel}\approx
1.54(5)$. This value deviates from the DIP value
$\nu_{\parallel}=1.506$ by less than $3\%$, comparable to the
deviations found for Models I and II in the opposite direction. The
minor deviations of the curves for larger $\Delta$ at small
$\Delta^{\nu_{\parallel}}t$ stem from early-time corrections to
scaling, which, as remarked in Sec.~\ref{sec:3}, render the data
collapse technique prone to systematic errors.

Finally, Table~\ref{tab:exps} summarizes the critical points and the
critical exponents for all four models. For Models I and II, the
estimates of $\theta_I$, $\theta_R$, $\delta$, and $Z$ coincide with
the DIP values within error margins over the entire range of
superspreader fractions $q \le q_c$ and recovery rates $\nu_s$
($\nu$). The same holds for Model III with $D=10$ and $25$ ($\Lambda_c
\approx 3\times 10^{5}$ and $4\times 10^5$) and for Model IV with
$D=5$ ($\Lambda=31$). One can verify that all these exponent sets
satisfy the hyperscaling relation~\eqref{eqs:hyper} and the relation
$\theta_R=\theta_I+1$ [Eq.~\eqref{eqs:thetaIR}] within error margins.
The exponents $\nu_{\parallel}$ obtained from the data collapses for
Models I, II, and III are also consistent with the DIP value. For
Model IV with $D \ge 20$ ($\Lambda \ge 10^6$), although the asymptotic
exponents could not be determined, the critical recovery rate decays
exponentially with $D$ in accordance with Eq.~\eqref{eqs:nucD}.
Altogether, we find no evidence for any departure from the DIP
universality class, except for the crossover phenomena in Model IV,
whose timescale is set by $t_\times \sim 1/\nu_c$.

\section{Summary \label{sec:5}}

In this work, we have systematically investigated the non-equilibrium
critical behavior of the two-dimensional
susceptible-infected-recovered (SIR) model subjected to two extreme
forms of quenched spatial disorder: bimodal superspreader disorder
that accounts for epidemic hot spots, and power-law disorder that
pushes the disorder strength to even further extremes. By performing
extensive Monte Carlo simulations on large lattices, we tracked key
dynamical scaling observables and performed scaling collapses to
elucidate the stability of the SIR model, or more generally the
dynamical isotropic percolation (DIP) universality class, against
extreme disorder.

For bimodal superspreader distributions (Models I and II), even when
the interaction neighborhood is substantially expanded up to
fourth-nearest neighbors ($l_n = 4$) and the recovery rates of
superspreaders are tuned to prolong their active lifespans, the
critical dynamics asymptotically converge to the clean DIP
universality class. This demonstrates the remarkable persistence of
the DIP fixed point against localized, highly infectious hot spots,
confirming the prediction of the Harris criterion (\(d\nu_\perp >
2\)).

Similarly, under strong power-law disorder distributions (Models III
and IV), the standard DIP scaling behavior persists up to enormous
disorder strengths. This robustness can be rationalized by mapping the
eventual outbreak onto a percolation problem, in which the
transmissibility $T_i$ of an infected individual plays the role of the
occupation probability of the bonds emanating from it. In the
strong-disorder limit, the outbreak further reduces to site
percolation of effective transmitters with $T_i \approx 1$, which
correctly predicts the critical points $\lambda_{bc} \to
1-p_c^{\mathrm{s}}$ for Model III and $\nu_c \propto
[2(1-p_c^{\mathrm{s}})]^D$ for Model IV.

For Model IV, the vanishing critical recovery rate in the
strong-disorder limit renders the transmission delays extremely
broadly distributed, which induces a drastically prolonged crossover.
The effective strength of disorder for the SIR dynamics in this case
is thus not measured by $\Lambda$, but rather by the temporal
heterogeneity of the transmission process. The effective exponent
values displayed on apparent plateaus or in the asymptotic
extrapolation may lead one to surmise potential novel fixed points.
However, due to the scarcity of recoveries before the timescale
$t_\times \sim 1/\nu_c$, all these perplexing phenomena can be
elucidated by a crossover from an SI-like regime to the final DIP
dynamics. During the crossover, the ensuing effective exponents are
nonuniversal and depend on $D$; they may mimic, e.g., the active-phase
value $\theta_I^{\mathrm{eff}} \approx 1$ for $D=30$, or an anomalous
plateau $\theta_I^{\mathrm{eff}} \approx 0.73$ followed by an upturn
to $\theta_I^{\mathrm{eff}} \approx 0.88$ for $D=40$, but are not
associated with an active fixed point or an IRFP. Indeed, simulations
of the disordered, recovery-free SI limit reproduce the early-time
dynamics of Model IV. After undergoing a large-scale recoveries at
$t\sim t_\times$ for the infected individuals, the competition between
infections and recoveries eventually drives the dynamics back toward
the DIP fixed point.

Our findings thus establish that the DIP universality class is a quite
robust asymptotic attractor for two-dimensional SIR spreading under
uncorrelated quenched spatial disorder, while extremely strong
disorder may induce prolonged crossovers before settling into the
asymptotic DIP dynamics. Hence, in stark contrast to the DP class,
where a locally supercritical rare region can be reinfected over and
over again, sustaining activity over times growing exponentially with
its volume and thereby giving rise to Griffiths phases and
IRFPs~\cite{vojta2005,vojta2006}, a rare region in the SIR model is
easily exhausted after a single infection and recovery. The Griffiths
mechanism is therefore absent in the SIR model, irrespective of the
disorder strength, so that the Harris criterion holds rather strictly.
For future studies, it may be interesting to explore whether
long-range correlated
disorder~\cite{weinrib1983,weinrib1984,schrenk2013,ibrahim2014}, or
spatiotemporally correlated disorder~\cite{vojta2016,barghathi2016},
or topological heterogeneity on complex
networks~\cite{newman2002b,odor2021,juhasz2012} can permanently
destabilize the DIP fixed point. It would also be interesting to
examine whether broadly distributed infectious periods, which would
remove the upper bound on the transmission delays, can lead to
genuinely anomalous dynamical
scaling~\cite{grassberger1997,kenah2007}.

\mycomment{
Discuss about why no infinite-randomness and Griffiths phases. Arguing
about Brazilian's paper: I guess they were wrong because their system
sizes were too small.
}

\begin{acknowledgments}
We are very much indebted to R\'{o}bert Juh\'{a}sz for helpful
discussions. This work is supported by the Hungarian National
Research, Development and Innovation Office NKFIH (Grant No.~K146736),
the National Natural Science Foundation of China (Grant No.~12675043),
the Fundamental Research Funds for the Central Universities (Grants
No.~GK202406016 and No.~GK202401002), and the Natural Science Basic
Research Program of Shaanxi Province (Grants No.~2026JC-YBQN-0021 and
No.~2026JC-YBMS-0012). Numerical work was partially done on KIFU
supercomputers (hpc.dkf.hu) of Hungary.
\end{acknowledgments}

\appendix
\raggedbottom
\section{Equivalence of averages for linear observables\label{appA}}
Consider Monte Carlo simulations with spatially quenched disorder, in
which exactly one thermal trajectory $\bm{\sigma}_i$ is run for each
disorder realization $\mathbf{J}_i$, where $\mathbf{J}_i$ stands for
$(\bm{\lambda},\bm{\nu})_i$ for the $i$-th sample. Then the
simultaneous average estimator reads:
\begin{equation}
	[\langle \mathcal{O} \rangle]_{\mathrm{av}}\simeq \hat{\mathcal{O}} = \frac{1}{M}\sum_{i=1}^{M}\mathcal{O}(\bm{\sigma}_i,\mathbf{J}_i)\,.
	\label{eqs:simest}
\end{equation}
In the limit $M\to\infty$, we should have $\hat{\mathcal{O}}=[\langle \mathcal{O} \rangle]_{\mathrm{av}}$, as for linear observables ($r=1$):
\begin{IEEEeqnarray}{rCl}
	[\langle \mathcal{O} \rangle]_{\mathrm{av}}&=&\sum_{\mathbf{J}}P(\mathbf{J})\left[ \sum_{\bm{\sigma}}P(\bm{\sigma}|\mathbf{J})\mathcal{O}(\bm{\sigma},\mathbf{J}) \right]^{r=1} \nonumber \\
	&=& \sum_{\mathbf{J}}\sum_{\bm{\sigma}}P(\mathbf{J})P(\bm{\sigma}|\mathbf{J})\mathcal{O}(\bm{\sigma},\mathbf{J})\nonumber \\
	&=& \sum_{\mathbf{J},\bm{\sigma}}P(\mathbf{J},\bm{\sigma})\mathcal{O}(\bm{\sigma},\mathbf{J})\nonumber \\
	&=& \hat{\mathcal{O}}\,,
	\label{eqs:equiv}
\end{IEEEeqnarray}
\vfill\null\break
\noindent where $P(\mathbf{J})$ is the distribution of all disorder
configurations, $P(\bm{\sigma}|\mathbf{J})$ is the conditional weight
of state $\bm{\sigma}$ given the fixed disorder $\mathbf{J}$, and
$P(\mathbf{J},\bm{\sigma})$ is the joint probability. For non-linear
observables ($r\neq 1$), such as  $[\langle \mathcal{O}
\rangle^2]_{\mathrm{av}}$ (i.e.,~$r=2$), the above equivalence breaks
down. In our simulations, we average over a large ensemble of
independent disorder realizations (typically $M = 2 \times 10^4$ runs)
of large systems ($L=4001$ or $6001$) to ensure the validity of
Eq.~\eqref{eqs:simest} and to track the dynamics for sufficient time.
\bibliographystyle{apsrev4-2}
\bibliography{DSIRref}

@article{janssen2005field,
  title={The field theory approach to percolation processes},
  author={Janssen, Hans-Karl and T{\"a}uber, Uwe C},
  journal={Ann.~Phys.},
  doi={10.1016/j.aop.2004.09.011},
  volume={315},
  number={1},
  pages={147--192},
  year={2005},
  publisher={Elsevier}
}

@article{janssen1985,
  title={Renormalized field theory of dynamical percolation},
  author={Janssen, Hans Karl},
  journal={Z.~Phys.~B},
  doi={10.1007/bf01303673},
  volume={58},
  number={4},
  pages={311--317},
  year={1985},
  publisher={Springer}
}

@article{tome2010,
  title={Critical behavior of the susceptible-infected-recovered model on a square lattice},
  author={Tom{\'e}, T{\^a}nia and Ziff, Robert M},
  journal={Phys.~Rev.~E},
  doi={10.1103/physreve.82.051921},
  volume={82},
  number={5},
  pages={051921},
  year={2010},
  publisher={APS}
}

@book{odor2008,
  title={Universality in nonequilibrium lattice systems: theoretical foundations},
  author={{\'O}dor, G{\'e}za},
  year={2008},
  publisher={World Scientific}
}

@article{odor2021,
  title={Nonuniversal power-law dynamics of susceptible infected recovered models on hierarchical modular networks},
  author={{\'O}dor, G{\'e}za},
  journal={Phys.~Rev.~E},
  doi={10.1103/physreve.103.062112},
  volume={103},
  number={6},
  pages={062112},
  year={2021},
  publisher={APS}
}

@article{odor2021e,
  title = {Erratum: {Nonuniversal} power-law dynamics of susceptible infected recovered models on hierarchical modular networks [{Phys. Rev. E} 103, 062112 (2021)]},
  author = {\'Odor, G\'eza},
  journal = {Phys.~Rev.~E},
  doi={10.1103/physreve.106.029901},
  volume = {106},
  issue = {2},
  pages = {029901},
  numpages = {1},
  year = {2022},
  month = {Aug},
  publisher = {APS},
}

@article{hinrichsen2000,
  title={Non-equilibrium critical phenomena and phase transitions into absorbing states},
  author={Hinrichsen, Haye},
  journal={Adv.~Phys.},
  doi={10.1080/00018730050198152},
  volume={49},
  number={7},
  pages={815--958},
  year={2000},
  publisher={Taylor \& Francis}
}

@book{henkel2008,
  title={Non-equilibrium phase transitions},
  author={Henkel, Malte and Hinrichsen, Haye and L{\"u}beck, Sven and Pleimling, Michel},
  volume={1},
  year={2008},
  publisher={Springer}
}

@book{tauber2014,
  title={Critical dynamics: a field theory approach to equilibrium and non-equilibrium scaling behavior},
  author={T{\"a}uber, Uwe C},
  year={2014},
  publisher={Cambridge University Press}
}

@article{munoz1999,
  title={Avalanche and spreading exponents in systems with absorbing states},
  author={Munoz, Miguel A and Dickman, Ronald and Vespignani, Alessandro and Zapperi, Stefano},
  journal={Phys.~Rev.~E},
  doi={10.1103/physreve.59.6175},
  volume={59},
  number={5},
  pages={6175},
  year={1999},
  publisher={APS}
}

@article{munoz1997,
  title={Survival probability and field theory in systems with absorbing states},
  author={Munoz, Miguel A and Grinstein, G and Tu, Yuhai},
  journal={Phys.~Rev.~E},
  doi={10.1103/physreve.56.5101},
  volume={56},
  number={5},
  pages={5101},
  year={1997},
  publisher={APS}
}

@article{grassberger1983,
  title={On the critical behavior of the general epidemic process and dynamical percolation},
  author={Grassberger, Peter},
  journal={Math.~Biosci.},
  doi={10.1016/0025-5564(82)90036-0},
  volume={63},
  number={2},
  pages={157--172},
  year={1983},
  publisher={Elsevier}
}

@article{grassberger1997,
  title={Spreading in media with long-time memory},
  author={Grassberger, Peter and Chat{\'e}, Hugues and Rousseau, Guillaume},
  journal={Phys.~Rev.~E},
  doi={10.1103/physreve.55.2488},
  volume={55},
  number={3},
  pages={2488},
  year={1997},
  publisher={APS}
}

@article{dammer2004,
  title={Spreading with immunization in high dimensions},
  author={Dammer, Stephan M and Hinrichsen, Haye},
  journal={J.~Stat.~Mech.~Theory Exp.},
  doi={10.1088/1742-5468/2004/07/p07011},
  volume={2004},
  number={07},
  pages={P07011},
  year={2004},
  publisher={IOP Publishing}
}

@article{jimenez2003,
  title={Epidemic processes with immunization},
  author={Jim{\'e}nez-Dalmaroni, Andrea and Hinrichsen, Haye},
  journal={Phys.~Rev.~E},
  doi={10.1103/physreve.68.036103},
  volume={68},
  number={3},
  pages={036103},
  year={2003},
  publisher={APS}
}

@article{cardy1985,
  title={Epidemic models and percolation},
  author={Cardy, John L and Grassberger, Peter},
  journal={J.~Phys.~A Math.~Theor.},
  doi={10.1088/0305-4470/18/6/001},
  volume={18},
  number={6},
  pages={L267},
  year={1985},
  publisher={IOP Publishing}
}

@article{kermack1927,
  title={A contribution to the mathematical theory of epidemics},
  author={Kermack, William Ogilvy and McKendrick, Anderson G},
  journal={Proc.~R.~Soc.~A: Math.~Phys.~Eng.~Sci.},
  doi={10.1098/rspa.1927.0118},
  volume={115},
  number={772},
  pages={700--721},
  year={1927},
  publisher={The Royal Society London}
}

@book{bailey1975,
  title={The Mathematical Theory of Infectious Diseases and its Applications},
  author={Bailey, Norman TJ},
  edition={2nd},
  publisher={Griffin},
  address={London},
  year={1975}
}

@book{murray2002,
  title={Mathematical Biology I. An Introduction},
  author={Murray, James Dickson},
  year={2002},
  publisher={Springer}
}

@article{zhao2013,
  title={{SIR} rumor spreading model in the new media age},
  author={Zhao, Laijun and Cui, Hongxin and Qiu, Xiaoyan and Wang, Xiaoli and Wang, Jiajia},
  journal={Physica A},
  doi={10.1016/j.physa.2012.09.030},
  volume={392},
  number={4},
  pages={995--1003},
  year={2013},
  publisher={Elsevier}
}

@book{stauffer2018,
  title={Introduction to percolation theory},
  author={Stauffer, Dietrich and Aharony, Ammon},
  year={2018},
  publisher={Taylor \& Francis}
}

@article{simon2020,
  title={The {SIR} dynamic model of infectious disease transmission and its analogy with chemical kinetics},
  author={Simon, Cory M},
  journal={PeerJ Phys.~Chem.},
  doi={10.7717/peerj-pchem.14},
  volume={2},
  pages={e14},
  year={2020},
  publisher={PeerJ Inc.}
}

@article{hartley2006,
  title={Hyperinfectivity: a critical element in the ability of V. cholerae to cause epidemics?},
  author={Hartley, David M and Morris Jr, J Glenn and Smith, David L},
  journal={PLoS Med.},
  doi={10.1371/journal.pmed.0030007},
  volume={3},
  number={1},
  pages={e7},
  year={2006},
  publisher={Public Library of Science San Francisco, USA}
}

@article{mukhamadiarov2021,
  title={Social distancing and epidemic resurgence in agent-based Susceptible-Infectious-Recovered models},
  author={Mukhamadiarov, Ruslan I and Deng, Shengfeng and Serrao, Shannon R and Nandi, Riya and Yao, Louie Hong and T{\"a}uber, Uwe C and others},
  journal={Sci.~Rep.},
  doi={10.1038/s41598-020-80162-y},
  volume={11},
  number={1},
  pages={1--8},
  year={2021},
  publisher={Nature Publishing Group}
}

@article{walker2020,
  title={The impact of COVID-19 and strategies for mitigation and suppression in low-and middle-income countries},
  author={Walker, Patrick GT and Whittaker, Charles and Watson, Oliver J and Baguelin, Marc and Winskill, Peter and Hamlet, Arran and Djafaara, Bimandra A and Cucunub{\'a}, Zulma and Olivera Mesa, Daniela and Green, Will and others},
  journal={Science},
  doi={10.1126/science.abc0035},
  volume={369},
  number={6502},
  pages={413--422},
  year={2020},
  publisher={American Association for the Advancement of Science}
}

@inproceedings{calafiore2020,
  title={A modified {SIR} model for the {COVID-19} contagion in {Italy}},
  author={Calafiore, Giuseppe C and Novara, Carlo and Possieri, Corrado},
  booktitle={2020 59th IEEE Conference on Decision and Control (CDC)},
  pages={3889--3894},
  year={2020},
  organization={IEEE}
}

@article{amaku2003,
  title={Vaccination against rubella: analysis of the temporal evolution of the age-dependent force of infection and the effects of different contact patterns},
  author={Amaku, Marcos and Coutinho, Francisco Ant{\^o}nio Bezerra and Azevedo, R S and Burattini, Marcelo Nascimento and Lopez, L F and Massad, Eduardo},
  journal={Phys.~Rev.~E},
  doi={10.1103/physreve.67.051907},
  volume={67},
  number={5},
  pages={051907},
  year={2003},
  publisher={APS}
}

@article{zou2010,
  title={Modeling the transmission dynamics and control of hepatitis B virus in {China}},
  author={Zou, Lan and Zhang, Weinian and Ruan, Shigui},
  journal={J.~Theor.~Biol.},
  doi={10.1016/j.jtbi.2009.09.035},
  volume={262},
  number={2},
  pages={330--338},
  year={2010},
  publisher={Elsevier}
}

@article{kim2020,
  title={Modeling influenza transmission dynamics with media coverage data of the 2009 {H1N1} outbreak in {Korea}},
  author={Kim, Yunhwan and Barber, Ana Vivas and Lee, Sunmi},
  journal={PLoS One},
  doi={10.1371/journal.pone.0232580},
  volume={15},
  number={6},
  pages={e0232580},
  year={2020},
  publisher={Public Library of Science San Francisco, CA USA}
}

@article{kenah2007,
  title={Second look at the spread of epidemics on networks},
  author={Kenah, Eben and Robins, James M},
  journal={Phys.~Rev.~E},
  doi={10.1103/physreve.76.036113},
  volume={76},
  number={3},
  pages={036113},
  year={2007},
  publisher={APS}
}

@article{souza2011,
  title={A new scale-invariant ratio and finite-size scaling for the stochastic susceptible--infected--recovered model},
  author={De Souza, David R and Tom{\'e}, T{\^a}nia and Ziff, Robert M},
  journal={J.~Stat.~Mech.~Theory Exp.},
  doi={10.1088/1742-5468/2011/03/p03006},
  volume={2011},
  number={03},
  pages={P03006},
  year={2011},
  publisher={IOP Publishing}
}

@article{souza2010,
  title={Stochastic lattice gas model describing the dynamics of the SIRS epidemic process},
  author={De Souza, David R and Tom{\'e}, T{\^a}nia},
  journal={Physica A},
  doi={10.1016/j.physa.2009.10.039},
  volume={389},
  number={5},
  pages={1142--1150},
  year={2010},
  publisher={Elsevier}
}

@article{harris1974,
  title={Effect of random defects on the critical behaviour of {Ising} models},
  author={Harris, A Brooks},
  journal={J.~Phys.~C Solid State Phys.},
  doi={10.1088/0022-3719/7/9/009},
  volume={7},
  number={9},
  pages={1671},
  year={1974},
  publisher={IOP Publishing}
}

@article{deng2020,
  title={Coupled two-species model for the pair contact process with diffusion},
  author={Deng, Shengfeng and Li, Wei and T{\"a}uber, Uwe C},
  journal={Phys.~Rev.~E},
  doi={10.1103/physreve.102.042126},
  volume={102},
  number={4},
  pages={042126},
  year={2020},
  publisher={APS}
}

@article{deng2023,
  title={Critical behavior of the diffusive susceptible-infected-recovered model},
  author={Deng, Shengfeng and {\'O}dor, G{\'e}za},
  journal={Phys.~Rev.~E},
  doi={10.1103/physreve.107.014303},
  volume={107},
  number={1},
  pages={014303},
  year={2023},
  publisher={APS}
}

@article{mccoy1968,
  title={Random impurities as the cause of smooth specific heats near the critical temperature},
  author={McCoy, Barry M and Wu, Tai Tsun},
  journal={Phys.~Rev.~Lett.},
  doi={10.1103/physrevlett.21.549},
  volume={21},
  number={8},
  pages={549},
  year={1968},
  publisher={APS}
}

@article{yoon1997,
  title={Superfluid Transition of H 4 e in Porous Gold},
  author={Yoon, Jongsoo and Chan, Moses HW},
  journal={Phys.~Rev.~Lett.},
  doi={10.1103/physrevlett.78.4801},
  volume={78},
  number={25},
  pages={4801},
  year={1997},
  publisher={APS}
}

@article{hooyberghs2003,
  title={Strong disorder fixed point in absorbing-state phase transitions},
  author={Hooyberghs, Jef and Igl{\'o}i, Ferenc and Vanderzande, Carlo},
  journal={Phys.~Rev.~Lett.},
  doi={10.1103/physrevlett.90.100601},
  volume={90},
  number={10},
  pages={100601},
  year={2003},
  publisher={APS}
}

@article{hooyberghs2004,
  title={Absorbing state phase transitions with quenched disorder},
  author={Hooyberghs, Jef and Igl{\'o}i, Ferenc and Vanderzande, Carlo},
  journal={Phys.~Rev.~E},
  doi={10.1103/physreve.69.066140},
  volume={69},
  number={6},
  pages={066140},
  year={2004},
  publisher={APS}
}

@article{rupp2003,
  title={Critical exponents of directed percolation measured in spatiotemporal intermittency},
  author={Rupp, Peter and Richter, Reinhard and Rehberg, Ingo},
  journal={Phys.~Rev.~E},
  doi={10.1103/physreve.67.036209},
  volume={67},
  number={3},
  pages={036209},
  year={2003},
  publisher={APS}
}

@article{takeuchi2009,
  title={Experimental realization of directed percolation criticality in turbulent liquid crystals},
  author={Takeuchi, Kazumasa A and Kuroda, Masafumi and Chat{\'e}, Hugues and Sano, Masaki},
  journal={Phys.~Rev.~E},
  doi={10.1103/physreve.80.051116},
  volume={80},
  number={5},
  pages={051116},
  year={2009},
  publisher={APS}
}

@article{vojta2005,
  title={Critical behavior and Griffiths effects in the disordered contact process},
  author={Vojta, Thomas and Dickison, Mark},
  journal={Phys.~Rev.~E},
  doi={10.1103/physreve.72.036126},
  volume={72},
  number={3},
  pages={036126},
  year={2005},
  publisher={APS}
}

@article{vojta2006,
  title={Rare region effects at classical, quantum and nonequilibrium phase transitions},
  author={Vojta, Thomas},
  journal={J.~Phys.~A Math.~Gen.},
  doi={10.1088/0305-4470/39/22/r01},
  volume={39},
  number={22},
  pages={R143--R205},
  year={2006}
}

@article{vojta2016,
  title={Spatiotemporal generalization of the Harris criterion and its application to diffusive disorder},
  author={Vojta, Thomas and Dickman, Ronald},
  journal={Phys.~Rev.~E},
  doi={10.1103/physreve.93.032143},
  volume={93},
  number={3},
  pages={032143},
  year={2016},
  publisher={APS}
}

@article{jensen1996,
  title={Temporally disordered bond percolation on the directed square lattice},
  author={Jensen, Iwan},
  journal={Phys.~Rev.~Lett.},
  doi={10.1103/physrevlett.77.4988},
  volume={77},
  number={25},
  pages={4988},
  year={1996},
  publisher={APS}
}

@article{barghathi2016,
  title={Contact process with temporal disorder},
  author={Barghathi, Hatem and Vojta, Thomas and Hoyos, Jos{\'e} A},
  journal={Phys.~Rev.~E},
  doi={10.1103/physreve.94.022111},
  volume={94},
  number={2},
  pages={022111},
  year={2016},
  publisher={APS}
}

@article{ibrahim2014,
  title={Enhanced rare-region effects in the contact process with long-range correlated disorder},
  author={Ibrahim, Ahmed K and Barghathi, Hatem and Vojta, Thomas},
  journal={Phys.~Rev.~E},
  doi={10.1103/physreve.90.042132},
  volume={90},
  number={4},
  pages={042132},
  year={2014},
  publisher={APS}
}

@article{anfray2026,
  title={Diffusion disorder in the contact process},
  author={Anfray, Valentin and Dhayal, Manisha and Shih, Hong-Yan and Vojta, Thomas},
  journal={arXiv preprint arXiv:2603.04844},
  doi={10.48550/arXiv.2603.04844},
  year={2026}
}

@article{juhasz2012,
  title={Rare-region effects in the contact process on networks},
  author={Juh{\'a}sz, R{\'o}bert and {\'O}dor, G{\'e}za and Castellano, Claudio and Munoz, Miguel A},
  journal={Phys.~Rev.~E},
  doi={10.1103/physreve.85.066125},
  volume={85},
  number={6},
  pages={066125},
  year={2012},
  publisher={APS}
}

@article{weinrib1983,
  title={Critical phenomena in systems with long-range-correlated quenched disorder},
  author={Weinrib, Abel and Halperin, Bertrand I},
  journal={Phys.~Rev.~B},
  doi={10.1103/physrevb.27.413},
  volume={27},
  number={1},
  pages={413},
  year={1983},
  publisher={APS}
}

@book{bunde1991,
  title={Fractals and disordered systems},
  author={Bunde, Armin and Havlin, Shlomo},
  year={1991},
  publisher={Springer-Verlag}
}

@article{brzeski2022,
  title={Percolation of hyperspheres in dimensions 3 to 5: from discrete to continuous},
  author={Brzeski, Piotr and Kondrat, Grzegorz},
  journal={J.~Stat.~Mech.~Theory Exp.},
  doi={10.1088/1742-5468/ac6519},
  volume={2022},
  number={5},
  pages={053202},
  year={2022},
  publisher={IOP Publishing and SISSA}
}

@article{tan2020,
  title={N-cluster correlations in four-and five-dimensional percolation},
  author={Tan, Xiao-Jun and Deng, You-Jin and Jacobsen, Jesper Lykke},
  journal={Front.~Phys.},
  doi={10.1007/s11467-020-0972-6},
  volume={15},
  number={4},
  pages={41501},
  year={2020},
  publisher={Springer}
}

@article{stauffer1975,
  title={Crossover scaling, correlation function and connectivity in dilute low temperature ferromagnets},
  author={Stauffer, D},
  journal={Z.~Phys.~B},
  doi={10.1007/bf01322360},
  volume={22},
  number={2},
  pages={161--171},
  year={1975},
  publisher={Springer}
}

@article{kaul1994,
  title={Detailed magnetization study of quenched random ferromagnets. II. Site dilution and percolation exponents},
  author={Kaul, SN and Babu, PD},
  journal={Phys.~Rev.~B},
  doi={10.1103/physrevb.50.9323},
  volume={50},
  number={13},
  pages={9323},
  year={1994},
  publisher={APS}
}

@article{seppala2002,
  title={Percolation in three-dimensional random field Ising magnets},
  author={Sepp{\"a}l{\"a}, Eira T and Pulkkinen, AM and Alava, Mikko J},
  journal={Phys.~Rev.~B},
  doi={10.1103/physrevb.66.144403},
  volume={66},
  number={14},
  pages={144403},
  year={2002},
  publisher={APS}
}

@article{cornette2006, 
  title={Percolation of polyatomic species on site diluted lattices},
  author={Cornette, V and Ramirez-Pastor, AJ and Nieto, F},
  journal={Phys.~Lett.~A},
  doi={10.1016/j.physleta.2006.01.007},
  volume={353},
  number={6},
  pages={452--458},
  year={2006},
  publisher={Elsevier}
}

@article{kundu2016,
  title={Percolation model with an additional source of disorder},
  author={Kundu, Sumanta and Manna, SS},
  journal={Phys.~Rev.~E},
  doi={10.1103/physreve.93.062133},
  volume={93},
  number={6},
  pages={062133},
  year={2016},
  publisher={APS}
}

@article{berg2023, 
  title={Percolation and conductivity in evolving disordered media},
  author={Berg, Carl Fredrik and Sahimi, Muhammad},
  journal={Phys.~Rev.~E},
  doi={10.1103/physreve.108.024132},
  volume={108},
  number={2},
  pages={024132},
  year={2023},
  publisher={APS}
}

@article{wu2005,
  title={Current flow in random resistor networks: The role of percolation in weak and strong disorder},
  author={Wu, Zhenhua and L{\'o}pez, Eduardo and Buldyrev, Sergey V and Braunstein, Lidia A and Havlin, Shlomo and Stanley, H Eugene},
  journal={Phys.~Rev.~E},
  doi={10.1103/physreve.71.045101},
  volume={71},
  number={4},
  pages={045101},
  year={2005},
  publisher={APS}
}

@article{weinrib1984, 
  title={Long-range correlated percolation},
  author={Weinrib, Abel},
  journal={Phys.~Rev.~B},
  doi={10.1103/physrevb.29.387},
  volume={29},
  number={1},
  pages={387},
  year={1984},
  publisher={APS}
}

@article{schrenk2013, 
  title={Percolation with long-range correlated disorder},
  author={Schrenk, Ken Julian and Pos{\'e}, Nicolas and Kranz, Julian J and Van Kessenich, LVM and Ara{\'u}jo, Nuno AM and Herrmann, Hans J{\"u}rgen},
  journal={Phys.~Rev.~E},
  doi={10.1103/physreve.88.052102},
  volume={88},
  number={5},
  pages={052102},
  year={2013},
  publisher={APS}
}

@article{juhasz2002, 
  title={Percolation in a random environment},
  author={Juh{\'a}sz, R{\'o}bert and Igl{\'o}i, Ferenc},
  journal={Phys.~Rev.~E},
  doi={10.1103/physreve.66.056113},
  volume={66},
  number={5},
  pages={056113},
  year={2002},
  publisher={APS}
}

@article{newman2002b,
  title={Spread of epidemic disease on networks},
  author={Newman, Mark E J},
  journal={Phys.~Rev.~E},
  doi={10.1103/physreve.66.016128},
  volume={66},
  number={1},
  pages={016128},
  year={2002},
  publisher={APS}
}

@article{sander2003, 
  title={Epidemics, disorder, and percolation},
  author={Sander, LM and Warren, CP and Sokolov, IM},
  journal={Physica A},
  doi={10.1016/s0378-4371(03)00176-6},
  volume={325},
  number={1-2},
  pages={1--8},
  year={2003},
  publisher={Elsevier}
}

@article{forgacs2022,
  title={Using active matter to introduce spatial heterogeneity to the susceptible infected recovered model of epidemic spreading},
  author={Forg{\'a}cs, P and Lib{\'a}l, A and Reichhardt, C and Hengartner, N and Reichhardt, CJO},
  journal={Sci.~Rep.},
  doi={10.1038/s41598-022-15223-5},
  volume={12},
  number={1},
  pages={11229},
  year={2022},
  publisher={Nature Publishing Group UK London}
}

@article{sakaguchi2021,
  title={Slow decay of infection in the inhomogeneous susceptible-infected-recovered model},
  author={Sakaguchi, Hidetsugu and Nakao, Yuta},
  journal={Phys.~Rev.~E},
  doi={10.1103/physreve.103.012301},
  volume={103},
  number={1},
  pages={012301},
  year={2021},
  publisher={APS}
}

@article{ruslan2022, 
  title = {Effects of lattice dilution on the nonequilibrium phase transition in the stochastic susceptible-infectious-recovered model},
  author = {Mukhamadiarov, Ruslan I. and T\"auber, Uwe C.},
  journal = {Phys.~Rev.~E},
  doi={10.1103/physreve.106.034132},
  volume = {106},
  issue = {3},
  pages = {034132},
  numpages = {8},
  year = {2022},
  month = {Sep},
  publisher = {APS},
}

@article{ferraz2022, 
  title={A non-absorbing {SIR} stochastic lattice gas model on hybrid lattices},
  author={Ferraz, Carlos Handrey Araujo},
  journal={Phys.~Lett.~A},
  doi={10.1016/j.physleta.2021.127871},
  volume={424},
  pages={127871},
  year={2022},
  publisher={Elsevier}
}

@article{ferraz2024, 
  title={Critical Behavior of the Stochastic SIR Model on Random Bond-Diluted Lattices: CHA Ferraz, JLS Lima},
  author={Ferraz, Carlos Handrey A and Lima, Jos{\'e} Luiz S},
  journal={J.~Stat.~Phys.},
  doi={10.1007/s10955-024-03295-8},
  volume={191},
  number={6},
  pages={77},
  year={2024},
  publisher={Springer}
}

@article{carlon2001, 
  title={Disorder induced cross-over effects at quantum critical points},
  author={Carlon, Enrico and Lajk{\'o}, P{\'e}ter and Igl{\'o}i, Ferenc},
  journal={Phys.~Rev.~Lett.},
  doi={10.1103/physrevlett.87.277201},
  volume={87},
  number={27},
  pages={277201},
  year={2001},
  publisher={APS}
}

@article{igloi2005,
  title={Strong disorder RG approach of random systems},
  author={Igl{\'o}i, Ferenc and Monthus, C{\'e}cile},
  journal={Phys.~Rep.},
  doi={10.1016/j.physrep.2005.02.006},
  volume={412},
  number={5-6},
  pages={277--431},
  year={2005},
  publisher={Elsevier}
}

@book{nc2007,
  title={Numerical Recipes 3rd Edition: The Art of Scientific Computing},
  author={Press, William H and Teukolsky, Saul A and Vetterling, William T and Flannery, Brian P},
  publisher={Cambridge University Press},
  year={2007}
}

@book{parisi1986,
author = {Mezard, M and Parisi, G and Virasoro, M},
title = {Spin Glass Theory and Beyond},
publisher = {WORLD SCIENTIFIC},
year = {1986},
doi = {10.1142/0271},
address = {},
edition   = {}
}

@article{parisi2010,
    author = "Parisi, Giorgio",
    title = "{Field theory and the physics of disordered systems}",
    year = "2010",
    journal = "PoS",
    doi={10.22323/1.109.0023},
    volume = "HRMS2010",
    note = "Contribution to: Quarks, Strings and the Cosmos - Hector Rubinstein Memorial Symposium",
}

@article{wiese2022,
  title={Theory and experiments for disordered elastic manifolds, depinning, avalanches, and sandpiles},
  author={Wiese, Kay J{\"o}rg},
  journal={Rep.~Prog.~Phys.},
  doi={10.1088/1361-6633/ac4648},
  volume={85},
  number={8},
  pages={086502},
  year={2022},
  publisher={IOP Publishing}
}

@article{dupuis2021,
  title={The nonperturbative functional renormalization group and its applications},
  author={Dupuis, Nicolas and Canet, L{\'e}onie and Eichhorn, Astrid and Metzner, Walter and Pawlowski, Jan M and Tissier, Matthieu and Wschebor, Nicol{\'a}s},
  journal={Phys.~Rep.},
  doi={10.1016/j.physrep.2021.01.001},
  volume={910},
  pages={1--114},
  year={2021},
  publisher={Elsevier}
}

@article{xun2021,
  title={Site percolation on square and simple cubic lattices with extended neighborhoods and their continuum limit},
  author={Xun, Zhipeng and Hao, Dapeng and Ziff, Robert M},
  journal={Phys.~Rev.~E},
  doi={10.1103/physreve.103.022126},
  volume={103},
  number={2},
  pages={022126},
  year={2021},
  publisher={APS}
}

@article{koza2014,
  title={Percolation of overlapping squares or cubes on a lattice},
  author={Koza, Zbigniew and Kondrat, Grzegorz and Suszczy{\'n}ski, Karol},
  journal={J.~Stat.~Mech.~Theory Exp.},
  doi={10.1088/1742-5468/2014/11/p11005},
  volume={2014},
  number={11},
  pages={P11005},
  year={2014},
  publisher={IOP Publishing and SISSA}
}

@article{newman2000,
  title={Efficient {Monte Carlo} algorithm and high-precision results for percolation},
  author={Newman, M E J and Ziff, R M},
  journal={Phys.~Rev.~Lett.},
  doi={10.1103/physrevlett.85.4104},
  volume={85},
  number={19},
  pages={4104},
  year={2000},
  publisher={APS}
}

@article{cieplak1994,
  title={Optimal paths and domain walls in the strong disorder limit},
  author={Cieplak, Marek and Maritan, Amos and Banavar, Jayanth R},
  journal={Phys.~Rev.~Lett.},
  doi={10.1103/physrevlett.72.2320},
  volume={72},
  number={15},
  pages={2320},
  year={1994},
  publisher={APS}
}

@article{porto1997,
  title={Optimal path in strong disorder and shortest path in invasion percolation with trapping},
  author={Porto, Markus and Havlin, Shlomo and Schwarzer, Stefan and Bunde, Armin},
  journal={Phys.~Rev.~Lett.},
  doi={10.1103/physrevlett.79.4060},
  volume={79},
  number={21},
  pages={4060},
  year={1997},
  publisher={APS}
}

\end{document}